%% file: arxiv_root.tex
\documentclass[11pt,a4paper,onecolumn]{article}

\usepackage[T1]{fontenc}
\usepackage[utf8]{inputenc}
\usepackage{lmodern}
\usepackage[margin=25mm]{geometry}
\usepackage{microtype}

\usepackage{amsmath,amssymb,amsfonts}

\usepackage{graphicx}
\usepackage{booktabs}
\usepackage{tabularx}
\usepackage{array}
\usepackage{caption}
\usepackage{xcolor}

\usepackage{cite}
\usepackage{xurl}
\usepackage[hidelinks]{hyperref}

\newcounter{algorithm}

\newcommand{\longrefurl}[1]{%
	\href{#1}{\nolinkurl{#1}}%
}

\title{Execution-Aligned Residual Force Control with Causal Model-Error Correction in Nonstationary Contact}

\author{
	Mengduo Zhu\textsuperscript{1}\thanks{Corresponding author: \texttt{mengduo.zhu@mail.polimi.it}},\quad
	Mohsen Jalaeian Farimani\textsuperscript{2}\\[5pt]
	\small\textsuperscript{1}School of Industrial and Information Engineering (SIIE), Politecnico di Milano, Milan, Italy	\\[3pt]
	\small\textsuperscript{2}Department of Electronics, Information and Bioengineering (DEIB), Politecnico di Milano, Milan, Italy
}
\date{}

\begin{document}
\maketitle

\begin{abstract}
	Accurate environment estimates do not necessarily improve residual force tracking when stateful constraints determine which actions are executed. We study a Franka Panda in MuJoCo with within-task contact-stiffness changes, a fixed force-PI and Cartesian impedance baseline, and bounded position residuals. Finite-menu forecasts propagate native command mapping, lease, rate limits, and corrected-feedback continuation. A four-parameter correction learns from already arrived executed-reference replay errors; its offline initialization and online fitting targets are distinguished. Point prediction is compared with dynamic empirical and fixed conservative penalties under identical authority. Eight matched-state development captures yield 80 short branches; independent evaluation comprises 40 full-policy runs across four new physical configurations and two observation conditions. Causal correction reduces 300-ms action-cost prediction MAE by approximately 13.3\%, but leaves development selections unchanged and worsens 100-ms MAE. The causal point policy improves configuration-equal primary force MSE by 1.57\% over corrected feedback and 0.24\% over frozen prediction. The latter increment is concentrated and includes readiness/fallback effects; late-tail tracking worsens relative to feedback. The dynamic penalty increases primary MSE by 1.34\% relative to causal point prediction. These results establish limited point-policy gains and an adverse result for the tested empirical penalty, without demonstrating calibrated action risk or general belief-aware control superiority.
\end{abstract}

\section{Introduction}
Contact properties can change during a manipulation task while the commanded motion and desired force remain unchanged. A residual controller must decide whether modifying an operating feedback loop's reference will improve force tracking. Stiffness accuracy alone cannot resolve this decision: authorization, lease expiry, saturation, and rate limits determine whether and for how long a proposal is executed.

This paper studies a Franka Panda contacting a compliant environment with within-task stiffness changes. A fixed Cartesian impedance and force proportional--integral (PI) controller receives a bounded normal-position residual. All compared policies share a causal measurement-bias correction and the same execution authority. Two questions guide the study:

\textbf{RQ1:} Does a low-dimensional correction driven by arrived executed-reference replay errors improve prediction and closed-loop tracking under matched authority?

\textbf{RQ2:} Does a dynamic empirical error penalty add control value beyond the corresponding point predictor and fixed conservatism?

The contributions are: (i) finite-menu prediction that propagates native command mapping, lease, rate limits, and corrected-feedback continuation; (ii) an arrived-only four-parameter model-error correction with explicit replay and deployment domains; and (iii) matched evaluation showing limited, concentrated point-policy gains and a negative primary-metric result for the tested dynamic penalty. Traceable implementation supports these findings. The comparisons retain readiness/fallback effects and do not separately isolate the shared bias correction or feedback continuation.

\section{RELATED WORK AND RESEARCH QUESTION}
\subsection{Contact prediction, reference regulation, and residual control}
Impedance control provides a compliant interaction baseline \cite{Hogan1985}. Contact manipulation combines motion and force objectives with uncertain environment properties \cite{Suomalainen2022}; variable-impedance learning is one way to adapt that interaction \cite{AbuDakka2020}. Residual reinforcement learning combines conventional feedback with learned corrections for contact-rich tasks \cite{Johannink2019}. Structured prediction approaches include data-efficient contact models \cite{Khader2020} and differentiable compliant-contact primitives for estimation and predictive control \cite{Haninger2024}.

Close precedents include the recursively tuned implicit force controller and predictive reference governor of \cite{ParigiPolverini2020}, ORACLE's optimization of residual interaction actions through a learned environment model \cite{Petrone2026}, and neural interaction-model augmentation \cite{Saad2025}. Reference and command governors more broadly manage constraints through controlled reference modification \cite{Garone2017}. The present study holds the inner controller fixed and examines a finite residual menu under an explicit stateful execution contract. The question is whether arrived-error correction improves selection after native mapping and feedback continuation.

Polverini in \cite{ParigiPolverini2020} used prediction to govern the reference to a recursively tuned force controller, and ORACLE \cite{Petrone2026} selects a residual using a learned interaction model. We keep the PI and impedance loops fixed, map proposals to commands available in the governor's current state, and score only distinct commands that pass the governor checks and yield a valid forecast. Each rollout propagates pending commands, the remaining lease, slew limits and subsequent feedback decisions. The causal point policy updates its mechanical force correction from discrepancies observed once the executed references and their corresponding force measurements have arrived.

\subsection{Online error correction and decision value}
Sensorless force and stiffness estimates can support impedance tuning \cite{Roveda2021}. Online force estimation has also been incorporated into force-feedback predictive control \cite{Jordana2024}, while adaptive contact-implicit control uses online residual learning \cite{Huang2024}. Tracy et al. in \cite{Tracy2025} learn compact quasi-static force models, retain parameter uncertainty, and use them for connector insertion. These works motivate estimating the mismatch relevant to interaction, rather than relying exclusively on a fixed nominal model.

Disturbance estimation in offset-free predictive control \cite{Maeder2009} and control-oriented identification \cite{Formentin2021} connect model correction with closed-loop objectives. Task-based learning \cite{Donti2017}, decision-focused ranking \cite{Mandi2022}, and feedback-policy rollout \cite{Bertsekas2024} distinguish prediction accuracy from the quality of the resulting decision. Here the correction is learned from executed-reference replay, whereas the decision requires a candidate forward forecast. Their errors are defined separately: sealing a parameter vector before a label arrives does not make subsequently executed references known at the original decision.

\subsection{Uncertainty and the boundary of safety claims}
Learning-based predictive control encompasses model and constraint adaptation \cite{Hewing2020b}. Probabilistic dynamics \cite{Chua2018}, cautious Gaussian-process predictive control \cite{Hewing2020a}, and conformal controller robustification \cite{Chee2024} provide different constructions of uncertainty. Baseline bootstrapping \cite{Laroche2019} and non-exchangeable conformal risk control \cite{Farinhas2024} require their own data and loss assumptions. The statistic tested here is instead an exponentially weighted replay-error radius. A fixed-radius comparator distinguishes its observed behavior from ordinary conservatism, although the comparison also changes penalty magnitude.

Safety filters and predictive force control require explicit backup, model, and constraint assumptions \cite{Matschek2023,Wabersich2021}. Stability of changing interaction behavior and passivity-based force--impedance control likewise have distinct conditions \cite{Haddadin2024,Kronander2016}. Here these constructions motivate an empirical comparison under bounded execution; their guarantees are not claimed.

\section{CONTROL SYSTEM AND INFORMATION FLOW}
\subsection{Plant, task, and baseline force controller}
The simulator contains a seven-joint Franka Panda and a normal compliant contact environment. The environment has effective mass $m_e=0.20$ kg and damping $b_e=20$ N\,s\,m$^{-1}$. Its stiffness changes according to a registered step or ramp schedule. The desired normal force is $F_d=1$ N. Physical integration uses a 0.5-ms step in MuJoCo \cite{Todorov2012}. The inner Cartesian impedance loop runs at 1 kHz, the force proportional--integral (PI) loop at 100 Hz, and residual-management opportunities at 10 Hz. Predictive optimization is considered on a fixed 300-ms schedule; the common feedback policy remains active at the intervening management opportunities.

Let $x_n$ be displacement along the positive compression direction. The combined normal reference has the form
\begin{equation}
	x_{n,\mathrm{ref}}=x_{n,\mathrm{nom}}+x_{n,\mathrm{ff}}+u_{\mathrm{PI}}+r_{\mathrm{app}} .
	\label{eq:reference}
\end{equation}
Here $x_{n,\mathrm{ff}}$ is the retained physical feedforward, $u_{\mathrm{PI}}$ is the outer-loop correction, and $r_{\mathrm{app}}$ is the applied residual after the governor. Final-reference saturation and asymmetric push/release rate limits act on the composed reference, rather than allowing the residual to bypass the original constraints. The implemented outer-loop gains are $K_p=0.002$ m\,N$^{-1}$ and $K_i=0.0008$ m\,(N\,s)$^{-1}$, with retained anti-windup, a bounded integral state, activation behavior, and force filtering. The normal Cartesian impedance stiffness and damping are 160 N\,m$^{-1}$ and 65 N\,s\,m$^{-1}$; the tangential stiffness is 320 N\,m$^{-1}$. Table~\ref{tab:contract} summarizes the relevant fixed quantities.

The force PI and protective mechanisms continue to use their original observed-force path. The retained wrench feedforward is 0.75 N along world $-Z$, distinct from the normal-position feedforward in Eq.~\eqref{eq:reference}. Measurement-bias correction is introduced into the residual feedback and candidate forecast, not retroactively into the low-level controller. This distinction makes the experiment an intervention at the residual decision layer and preserves the baseline controller's meaning.

\begin{table}[t]\centering
	\caption{Fixed control and execution contract in the current experiment.}\label{tab:contract}
	\begin{tabularx}{\columnwidth}{@{}lX@{}}\toprule
		Quantity & Value or rule\\\midrule
		Physics / impedance / PI & 0.5 / 1 / 10 ms\\
		Management / optimization & 100 / 300 ms, fixed opportunities\\
		Desired normal force & 1 N\\
		PI gains & 0.002 m/N; 0.0008 m/(N\,s)\\
		Force filter / integral bound & 10 ms; $\pm5$ N\,s\\
		Residual target / slew rate & $\pm0.20$ mm; 0.40 mm/s\\
		Residual lease & 750 ms; KEEP does not renew\\
		Combined reference & $[-1,+2]$ mm relative correction\\
		Reference push / release rate & 2.0 / 0.5 mm/s\\
		Forecast horizon / step & 300 / 0.5 ms\\
		TRACK / EXIT & 32 / 8 s\\
		Point fit forgetting time & 5 s; four coefficients\\
		Dynamic / fixed radius & $2\max_h\sqrt{s_h}$ / 2.5 mN\\\bottomrule
	\end{tabularx}
\end{table}

\subsection{Independent wrench information and bias correction}
The observation path builds on the generalized-momentum residual of \cite{DeLuca2005}, which estimates external joint loading without measured joint acceleration. The observer principle and its robot-model and filtering dependencies are established prior work \cite{Haddadin2017}. Reconstructing a Cartesian wrench from joint residuals additionally requires an identifiable contact Jacobian; a pseudoinverse alone cannot recover unobservable force directions \cite{Magrini2014}. The implementation below retains an explicit numerical identifiability check rather than claiming a new force-sensing principle.

The observer maps external joint loading to a six-dimensional end-effector wrench using the current spatial Jacobian, then extracts the normal component $\widehat F_{\mathrm{mom}}$. It runs at 1 kHz with gain 40 s$^{-1}$ and a retained normal-identifiability check. ``Independent'' describes this observation path: it does not subtract simulated true force from measured force, but still depends on the robot model, joint states, and observer dynamics. Statistical independence of its errors is not assumed. Reconstruction, initialization, model differencing, and exception handling are specified in Supplement~\ref{sec:s_momentum}. The batch uses idealized torque/model inputs and does not validate hardware force sensing.

Let $F_o$ denote observed force and $\widehat F_{\mathrm{mom}}$ the observer's normal-force estimate. The implemented causal bias chain is
\begin{align}
	\overline F_{o,k}&=0.96\overline F_{o,k-1}+0.04F_{o,k},\\
	b_{\mathrm{raw},k}&=\overline F_{o,k}-\widehat F_{\mathrm{mom},k},\\
	\widehat b_k&=\widehat b_{k-1}+(b_{\mathrm{raw},k}-\widehat b_{k-1})/11 .
	\label{eq:bias}
\end{align}
Residual decisions use $F_c=F_{o,f}-\widehat b$, where $F_{o,f}$ is the original filtered observed force. The target is the error of this filtered control observation, not instantaneous ground-truth sensor bias. Forecasting holds the latest arrived $b_{\mathrm{raw}}$ and advances the same bias recurrence. Future force, bias, and bias-event time are unavailable. The initialized states and checkpoint treatment are retained in Supplement~\ref{sec:s_momentum}.

The nominal effective static gain of the robot--environment series stiffness is
\begin{equation}
	G_0=\frac{160\times650}{160+650}=128.395\ \mathrm{N\,m^{-1}}.
\end{equation}
The common feedback residual target is
\begin{equation}
	r_{\mathrm{fb}}=\mathrm{clip}_{\pm0.20\,\mathrm{mm}}\!
	\left(r_{\mathrm{app}}+0.25\frac{F_d-F_c}{G_0}\right).
	\label{eq:feedback}
\end{equation}
Thus ``feedback 0.25'' denotes a dimensionless residual-feedback gain; it is not the force-PI gain, an uncertainty threshold, or a 0.25-mm command. Every predictive policy is evaluated relative to this same continuously operating feedback policy.

\begin{table}[htbp]\centering
	\caption{Core signal domains. Forces are in N. Detailed acquisition, availability and source clocks are retained in Supplement~\ref{sec:s_signals}. Raw and filtered signals are not interchangeable.}\label{tab:signals}
	\begin{tabularx}{\textwidth}{@{}lXX@{}}\toprule
		Signal & Domain & Role\\\midrule
		$F_o$, $F_{o,f}$ & Observed raw force; original averaging/filter output & Raw replay labels; original PI and protective feedback, respectively\\
		$\overline F_o$, $\widehat F_{\rm mom}$ & Separate observed-force low pass; reconstructed normal wrench & Independent-path bias comparison\\
		$b_{\rm raw}$, $\widehat b$, $F_c$ & Raw bias difference; smoothed bias; $F_{o,f}-\widehat b$ & Bias forecast and corrected residual feedback\\
		$F_{\rm base}$, $x^\top w$ & Raw mechanical forecast and additive correction & Added before predicted averaging/filtering\\
		$q_i$ & Filtered observed-force forecast & $q_i-\widehat b$ enters candidate cost\\
		$e^{\rm replay}$, $U$ & Sealed raw executed-reference error; empirical RMS radius & Matured fit/radius diagnostics; heuristic score penalty\\
		$e^{\rm forecast}$ & Forward forecast error in its declared domain & Distinct from replay error and offline branch-cost error\\
		$F_{\rm true,f}$ & Filtered unperturbed simulated contact force & Offline physical scoring only\\\bottomrule
\end{tabularx}\end{table}

Platform displacement, velocity, and acceleration are currently available simulated slide states, including registered observation perturbations. In particular, acceleration is the current MuJoCo $qacc$, not a noisy-encoder derivative; hardware would require corresponding sensing. The full input-provenance table is in Supplement~\ref{sec:s_inputs}. The EKF point estimate actively feeds prediction, while released recurrent-packet validity enters common protection as described below.
Table~\ref{tab:signals} summarizes the core signal definitions, domains, and roles.

\subsection{Stateful authorization and reference execution}
The requested target is mapped to a native command before execution. KEEP preserves the authorized target without renewing its lease. A smaller target of the same sign is mapped to REDUCE, which also does not imply a new lease. A zero target withdraws existing authority. An attempted sign reversal first withdraws the current residual; opposite-sign authority can be established only at a later legal opportunity. A newly accepted UPDATE supplies a target and lease under the original governor rules. Pending commands, deferred withdrawal, current applied residual, and remaining lease are part of the state.

Consequently, two numerical target requests can produce the same actual trajectory, while the same requested target issued at different times can produce different trajectories. Protective withdrawal and the retained feedback-reduction priorities take precedence over predictive selection. Each candidate is preflighted using a copy of the native governor. Rejected or unavailable candidates are not treated as executed alternatives. Lease expiration, saturation, and slew limiting remain active in both real and predicted execution.

\begin{figure}[!htb]
	\centering
	\includegraphics[width=\linewidth,height=0.43\textheight,keepaspectratio]
	{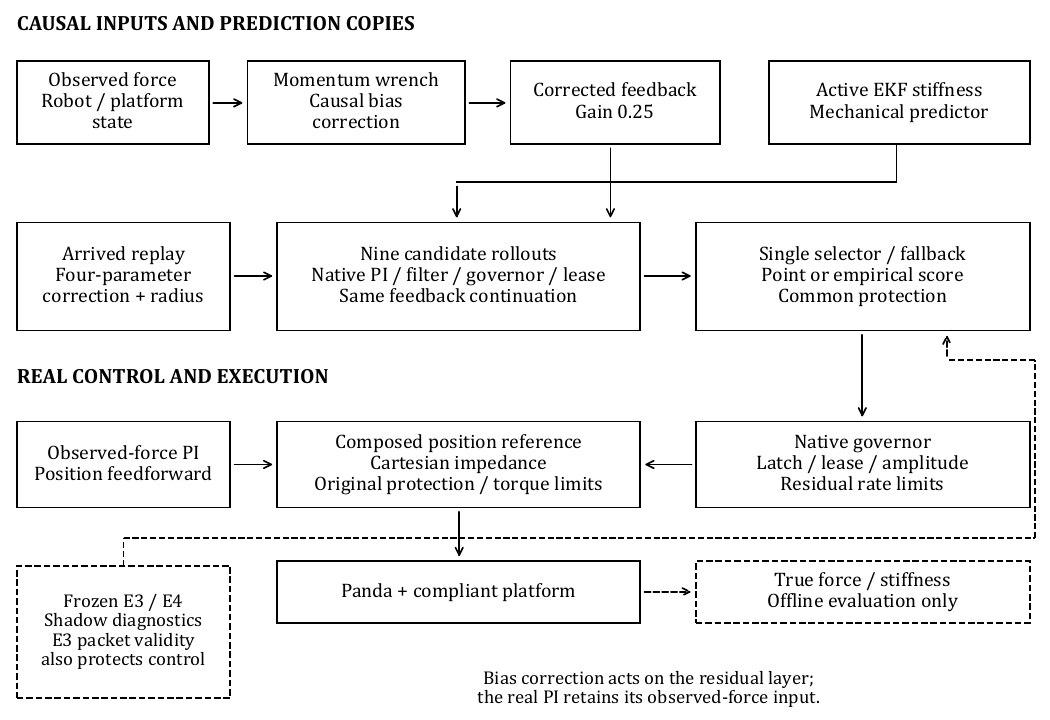}
	\caption{Implemented information and execution paths. Active EKF stiffness feeds the mechanical predictor. Frozen recurrent/transformer outputs are recorded; recurrent packet validity also feeds the common inherited availability protection (dashed link). Their variance is not the empirical replay radius. A single selector/fallback submits to the real governor; prediction copies do not alter real PI input. True signals serve only offline evaluation.}
	\label{fig:framework}
\end{figure}

The mechanical predictor uses the EKF point estimate. The frozen recurrent stream (E3: EKF plus gated recurrent unit) additionally retains an inherited availability check: packet identity/clock, finite stiffness in $[50,3000]$ N/m, and age at most 20 ms. An unavailable stream can trigger priority withdrawal of existing authority. Its variance and the frozen transformer output (E4: EKF plus transformer) do not enter candidate scoring or the empirical radius. Future prediction assumes a healthy scheduled packet stream with held numerical estimates; future availability loss is not predicted. Thus describing both learned channels as entirely inactive would omit a shared protection dependency, although this experiment does not isolate its benefit.
Figure~\ref{fig:framework} illustrates the overall control architecture and information flow.

\section{EXECUTION-ALIGNED SHORT-HORIZON PREDICTION}
\subsection{Local mechanical predictor}
The prediction state includes normal displacement $y$, velocity $v$, and the current acceleration. At an anchor $a$, the current simulated observation state and a causally available extended Kalman filter (EKF) stiffness estimate $\widehat K_a$ are frozen for the local forecast. The identified acceleration model is
\begin{equation}
	\begin{split}
		\dot v={}&a_a+\frac{1}{m_e+\alpha m_r}
		\big[160\gamma(u-u_a)\\
		&-(b_e+65\beta)(v-v_a)
		-(160\gamma+\widehat K_a)(y-y_a)\big],
	\end{split}
	\label{eq:mechanics}
\end{equation}
with $\dot y=v$. Here $m_r$ is the current normal effective robot inertia and $u$ is the composed reference generated by the forecast controller. The dimensionless identified coefficients are $\alpha=1.19690445$, $\beta=1.25950244$, and $\gamma=0.93949785$. They are inherited from a prior development-only identification and remain fixed throughout the current experiment. They adjust effective inertia, impedance damping, and reference-response stiffness, respectively; they are not estimates of future environment changes.

The observation-domain force increment is reconstructed as
\begin{equation}
	\widehat F_o(t)=F_{o,a}+m_e(\dot v-a_a)
	+b_e(v-v_a)+\widehat K_a(y-y_a).
	\label{eq:force}
\end{equation}
The model is integrated with fourth-order Runge--Kutta at the physical step. Future stiffness is held at the anchor estimate. This deliberately causal forecast cannot predict an unannounced stiffness change before its effects become observable. The simulated future controller receives its own predicted observations, not the future observations from the recorded experiment.

The 1-kHz scalar EKF estimates $\theta=\log K$, with $K$ expressed in N/m, starting from $K_0=650~\mathrm{N/m}$ and log-state variance $P_0=(300/650)^2$. Its random-walk prediction preserves the mean and adds process variance $Q_k=0.05^2\Delta t_k$, with $\Delta t_k$ in seconds. From the observed normal force and simulated support compression $y$, velocity $v$ and acceleration $a$, it forms $z=F_o-m_e a-b_e v$, with $m_e=0.20~\mathrm{kg}$, $b_e=20~\mathrm{N\,s/m}$ and observation model $h(\theta)=e^\theta y$. The nominal measurement variances for $y$, $v$ and $a$ are zero, giving $R=(0.005~\mathrm{N})^2$. During TRACK, updates require finite inputs, available acceleration, a positive measurement-time increment, $F_o\geq0.20~\mathrm{N}$ and $y\geq0.20~\mathrm{mm}$, and use the Joseph form for the covariance. The estimate is bounded to $[50,3000]~\mathrm{N/m}$, and each rollout requires a valid, unclipped update at its own anchor measurement time $M_a$ and holds that stiffness throughout the forecast.

\subsection{Candidate menu and continuation policy}
At an eligible optimization opportunity, the finite menu contains the effective feedback command, KEEP, HALF of the authorized target, WITHDRAW, four absolute targets ($\pm0.10$ and $\pm0.20$ mm), and the analogous feedback proposal with gain 0.5. All nine proposals pass through the same semantic mapping and governor preflight. Distinct proposal names may therefore become identical native commands. No candidate is assigned additional rate, amplitude, or renewal authority.

\begin{table}[htbp]\centering
	\caption{Registered proposal order before native preflight. $r_A$ is the authorized target and $r_{\rm app}$ the applied residual. Millimetres are display units; implementation uses metres.}\label{tab:menu}
	\begin{tabularx}{\textwidth}{@{}clX@{}}\toprule
		Order & Proposal & Request and native semantics\\\midrule
		0 & FB0.25 & Effective corrected-feedback command; reference candidate for relative cost\\
		1 & KEEP & Preserve current authorization and lease; submit no new target\\
		2 & HALF & Request $0.5r_A$; map to same-sign REDUCE where legal\\
		3 & WITHDRAW & Request zero authority; applied residual remains slew limited\\
		4--7 & Absolute targets & $-0.20,-0.10,+0.10,+0.20$ mm, in this order; native mapping still applies\\
		8 & FB0.5 & Analogous feedback request with gain 0.5, within unchanged authority\\\bottomrule
	\end{tabularx}
\end{table}

The requested numerical target is distinct from its mapped native target and from $r_{\mathrm{app}}(t)$. Exact duplicates of (native action, mapped target) are marked \texttt{NATIVE\_ALIAS} and skipped in fixed order; different native commands that happen to generate the same finite-horizon physical trajectory are not merged by a physical-equivalence test. Such commands can therefore have different mapped-target penalties. Sign reversal first maps to WITHDRAW; KEEP and REDUCE do not renew the lease. Native rejection and priority withdrawal remain authoritative. Selection starts at feedback score zero and changes only for a strictly lower score, preserving the first candidate on ties.

Each rollout first submits the candidate to a copied governor; latching and installation then follow the native schedule. Subsequent management opportunities use the same corrected gain-0.25 feedback law in Eq.~\eqref{eq:feedback}, with the predicted force and bias-filter evolution. The rollout includes the PI state, force filter, final-reference constraints, current lease, pending commands, and autonomous continuation. It does not artificially preserve a candidate for 300 ms when the continuation would update or withdraw it earlier.

Let $q_i(k)$ be the filtered observed-force forecast for candidate $i$, obtained after propagating the retained force filter, and $\widehat b(k)$ its common causal bias forecast. This filtered score signal is distinct from the raw observation-domain force in Eq.~\eqref{eq:force} and the raw maturity label below. Relative to feedback candidate $0$, the point action-cost increment is
\begin{equation}
	\begin{split}
		\widehat{\Delta J}_i=\frac{1}{600}\sum_{k=1}^{600}
		\Big[&(q_i(k)-\widehat b(k)-F_d)^2\\
		&-(q_0(k)-\widehat b(k)-F_d)^2\Big].
	\end{split}
	\label{eq:relative}
\end{equation}
This compares candidate and baseline under a shared continuation, rather than comparing an isolated action with a zero-residual future that is unavailable online. The stable candidate order in Table~\ref{tab:menu} is the registered tie breaker. If no legal candidate has a lower penalized score than the feedback candidate, the controller retains feedback.

The forecast covers the half-open 300-ms interval at 0.5-ms resolution, with corrected-feedback continuation at $D+100$ and $D+200$ ms. Coefficients, anchor stiffness, innovation rates and radius are held, while the additive correction varies with elapsed time. The initial unobserved half-step, filter schedule and exact endpoint weighting are given in Supplement~\ref{sec:s_timing}.

The 300-ms horizon spans three management periods. In the three of eight development captures where the selected command improved on feedback, the true filtered force first diverged from the feedback trajectory 111--121~ms after the decision. A 100-ms horizon would miss that response, while a longer horizon would extend the assumption of constant anchor stiffness. The inherited $\pm0.20~\mathrm{mm}$ target bound limits the excursion that a sustained selection can request. The $0.40~\mathrm{mm/s}$ slew limit permits at most $0.12~\mathrm{mm}$ of residual travel per horizon. A tighter target bound can restrict useful correction, while a wider one allows a mistaken selection to request a larger displacement.

\subsection{Causal timing and checkpoint contract}
Each input packet carries measurement time $M$, decision-availability time $D$, epoch, and sequence identifier, with $D-M=0.5$ ms in this implementation. Packet continuity, reference continuity, and estimator-source timing are checked. A newly arrived observation can update the model only after its availability time. The candidate decision then uses the corresponding immutable snapshot. Native submission and locking occur on their own controller clocks; prediction time is not substituted for measurement time.

\begin{figure}[htbp]
	\centering
	\includegraphics[width=\linewidth,height=0.21\textheight,keepaspectratio]
	{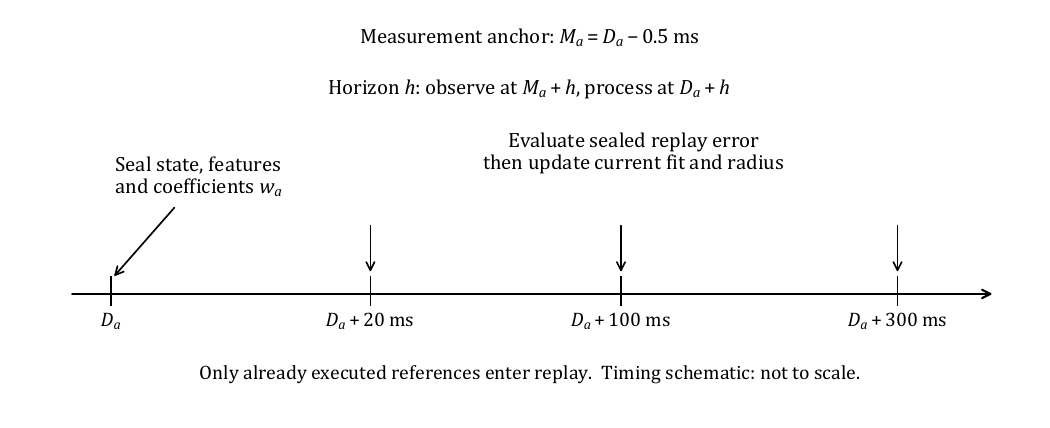}
	\caption{Causal replay and forward prediction have different information sets. State, features and coefficients are sealed at anchor $D_a$, not at the first maturity tick. A label measured at $M_a+h$ is processed on the 1-ms poll at $M_a+h+0.5$ ms (nominally $D_a+h$ here). Its feature elapsed time is $h-0.5$ ms. The sealed error is computed before fitting; the log row contains it after the update. Only already executed references enter replay.}
	\label{fig:timing}
\end{figure}

Same-state development branches restore the complete plant, controller, estimator, queue, random and correction state (Supplement~\ref{sec:s_checkpoint}). Deterministic repeats and agreement before the first permitted execution difference test restoration. Requested-target differences alone are insufficient: applied residual and force separation are checked separately. Figure~\ref{fig:timing} summarizes the arrived-only sequence.

\section{CAUSAL MODEL-ERROR CORRECTION AND UNCERTAINTY}
\subsection{Arrived replay and the four-parameter update}
At decision availability $D_a$, the latest measurement has time $M_a=D_a-0.5$ ms. Historical replay over $h=20$ or 100 ms uses only references executed between $M_a-h$ and $M_a$. Its innovation rate is
\begin{equation}
	\phi_h=\{F_o(M_a)-F_{\mathrm{base}}(M_a\mid M_a-h,u_{\mathrm{exec}})\}/h .
	\label{eq:phi}
\end{equation}
With $A_\tau(t)=\tau(1-\exp(-t/\tau))$, define
\begin{equation}
	x(t)=[\phi_{20}A_{20}(t),\phi_{20}A_{100}(t),
	\phi_{100}A_{20}(t),\phi_{100}A_{100}(t)]^\top .
	\label{eq:features}
\end{equation}
Subscripts on $A$ denote milliseconds. The two innovation rates and $w$ are held at the decision. All candidates share this four-dimensional feature schedule; it contains no candidate identifier or action input, and its innovation rates are not recalculated from future observations during rollout. The additive correction $x(t)^\top w$ is applied to the \emph{raw} predicted force before the retained averaging queue and low-pass filter. Features have units N and coefficients are dimensionless. Candidate-dependent mechanics and feedback continuation still produce different trajectories; this is a common discrepancy correction, not learned action-dependent dynamics.

Every valid 100-ms management anchor stores its packet, replay state, innovation rates, and current $w_a$. At observation maturity $M_a+h$, $h\in\{20,100,300\}$ ms, its base model has been advanced along references that have actually arrived. Define the raw target and sealed replay error
\begin{align}
	z_{a,h}&=F_o(M_a+h)-F_{\mathrm{base}}(M_a+h\mid a,u_{\mathrm{exec}}),\label{eq:label}\\
	e^{\mathrm{replay}}_{a,h}&=z_{a,h}-x(h-0.5\,\mathrm{ms})^\top w_a .\label{eq:prequential}
\end{align}
The elapsed feature time is measured from $D_a$, whereas the replay observation horizon starts at $M_a$. The 1-kHz packet poll processes maturity at $D=M_a+h+0.5$ ms. In contrast, $e^{\mathrm{forecast}}_{i,h}$ compares a forecast made at the decision, with candidate-generated future references, against the later observed or true-filtered force in its declared domain. Sealing $w_a$ prevents using the same label to train and then evaluate its replay prediction; it does not turn $u_{\mathrm{exec}}$ into information known at $D_a$.

Let $G,g$ be data-only normal-equation statistics, initially zero, and $w=w_0$. Each mature label is evaluated under sealed $w_a$ before updating the fit. With $\widetilde x=x/s_F$, $s_F=0.010$ N, and $w^-$ the \emph{current} coefficients immediately before this label,
\begin{align}
	\nu&=z-x^\top w^-,\qquad
	\widetilde z=\{x^\top w^-+\operatorname{clip}_{\pm0.050\,\mathrm N}(\nu)\}/s_F,\label{eq:fitinnovation}\\
	\rho&=\begin{cases}1,&D_f<0,\\\exp[-(D-D_f)/(5\,\mathrm{s})],&\text{otherwise},\end{cases}\label{eq:fitforgetting}\\
	G&\leftarrow\rho G+\widetilde x\widetilde x^\top,\qquad
	g\leftarrow\rho g+\widetilde x\widetilde z,\label{eq:fitstatistics}\\
	w&\leftarrow\operatorname{clip}_{[-4,4]^4}
	[(G+I)^{-1}(g+w_0)],\qquad D_f\leftarrow D .\label{eq:update}
\end{align}
The unit ridge prior is added at each solve and does not decay. Numerical solve checks, initialization and failures are specified in Supplement~\ref{sec:s_operation}; limits on innovations and coefficients are numerical safeguards, not a stability result. Offline $w_0$ minimizes a filtered fixed-trajectory discrepancy, whereas this online update fits raw arrived-reference replay. Their units are compatible, but their objectives and initial filter states are not identical (Supplement~\ref{sec:s_identification}).

Offline calibration uses filtered force because candidate actions are scored in that domain. Online replay evaluates the discrepancy in raw force, where the correction enters the predicted force before filtering. This choice avoids initializing and advancing an additional force filter for each pending replay anchor. Under weak excitation, the fixed ridge prior in Eq.~\eqref{eq:update} can limit noise-driven changes in poorly identified coefficient directions by pulling them toward $w_0$. If the filtered and raw objectives favor different coefficients, the same pull can slow adaptation or retain a bias.

Anchors are iterated in creation order, then horizons in 20/100/300-ms order. Thus simultaneous labels from different anchors are processed older-anchor first, not globally shortest-horizon first. Later labels at the same $D$ see earlier updates and have $\rho=1$. Algorithm~\ref{alg:causal} specifies the surrounding operation order.

We fixed the 5-s forgetting time before independent evaluation to average evidence across successive anchors while discounting older contact conditions. After 5~s of elapsed update time, a past data contribution retains $e^{-1}$, or about 37\%, of its weight. Shorter memory gives individual labels more influence, while longer memory allows pre-change discrepancies to influence the fit for longer. The experiments did not jointly optimize the horizon, forgetting time and target bound.

\begin{figure}[htbp]
	\centering\begin{minipage}{0.98\textwidth}\fontsize{9}{11}\selectfont\raggedright
		\hrule\vspace{5pt}
		\refstepcounter{algorithm}\label{alg:causal}
		\textbf{Algorithm \thealgorithm. Arrived-only correction and residual decision}\par\smallskip
		\begin{tabularx}{\linewidth}{@{}r>{\raggedright\arraybackslash}X@{}}
			& \textbf{A. Initialization or checkpoint restoration}\\
			1 & New run: set $w=w_0$, zero fit/radius statistics and counts, empty queues; readiness is false.\\
			2 & Checkpoint branch: restore these states and all plant/controller histories; do not restart the fit.\\[3pt]
			& \textbf{B. Arrived observations and mature labels}\\
			3 & On each arrived 1-ms packet, check $(M,D)$, epoch, sequence and executed-reference continuity.\\
			4 & Append the packet and actually executed references; predicted candidate references never enter this history.\\
			5 & Outside TRACK, without contact, or with nonpositive/nonfinite raw force: clear pending anchors only.\\
			6 & Otherwise advance pending replays using arrived references; process oldest anchors first.\\
			7 & Within each anchor, process horizons in 20/100/300-ms order.\\
			8 & Evaluate $z$ and sealed-$w_a$ replay error before fitting (Eqs.~\eqref{eq:label}--\eqref{eq:prequential}).\\
			9 & Update radius statistics from the \emph{unclipped} sealed error.\\
			10 & Compute the current-weight innovation and clipped fitting target using Eq.~\eqref{eq:fitinnovation}; update $G$ and $g$ using Eqs.~\eqref{eq:fitforgetting}--\eqref{eq:fitstatistics}.\\
			11 & Add the nondecaying prior; solve/check and clip the coefficients using Eq.~\eqref{eq:update}, update $D_f$, log the before/after state, and remove fully matured anchors.\\[3pt]
			& \textbf{C. Management opportunity and optimization submission}\\
			12 & With valid continuous history and current valid EKF, seal a new anchor and current features/weights.\\
			13 & Mark ready after a 300-ms label matures; readiness does not imply current eligibility or confidence.\\
			14 & Form an immutable snapshot; apply inherited protection and availability priorities first.\\
			15 & At an eligible optimization tick, choose $w_0$ (FP) or ready $w$ (CP/DU/FU) and the prescribed $U$.\\
			16 & Map/preflight candidates in governor copies; hold weights, stiffness and radius during each rollout.\\
			17 & Propagate PI, filters, limits, lease and corrected-feedback continuation; do not learn future labels.\\
			18 & Score relative to feedback in fixed order; unavailable prediction uses the common feedback fallback.\\
			19 & Submit only the selected native command on the real clock, under unchanged permissions.\\
		\end{tabularx}
		\smallskip Detailed polling, replay, failure and state rules are retained in Supplement~\ref{sec:s_operation}.\par
		\vspace{5pt}\hrule
	\end{minipage}
\end{figure}

Readiness and current eligibility remain distinct. Contact loss or EXIT clears pending anchors without resetting learned weights or maturity history; missing current information invokes feedback. Every full run starts afresh, while a branch restores complete state. No event-dependent reset is added (Supplement~\ref{sec:s_operation}).

\subsection{Empirical radius and signal-domain limitation}
For horizon $h$, with previous processed availability time $D_h$ and count $n_h$, the exact radius-statistic update is
\begin{align}
	\rho_h&=\begin{cases}0,&n_h=0,\\\exp[-(D-D_h)/(5\,\mathrm{s})],&n_h>0,\end{cases}\\
	s_h&\leftarrow\rho_hs_h+(1-\rho_h)(e^{\mathrm{replay}}_{a,h})^2,\\
	D_h&\leftarrow D,\qquad n_h\leftarrow n_h+1,\\
	U_{\mathrm{dyn}}&=2\max_{h\in\{20,100,300\}\mathrm{ms}}\sqrt{s_h}.\label{eq:radius}
\end{align}
An unobserved horizon contributes zero; absent new labels, its statistic is held, not decayed in wall time. Before any 300-ms label matures, adaptive prediction is unavailable. The radius uses unclipped \emph{raw replay} errors, whereas action costs use filtered forecasts $q_i$. No implemented transformation proves that this raw empirical statistic bounds filtered counterfactual error. The policy uses it directly in N as a heuristic; it is not a posterior standard deviation or a coverage guarantee.

With a registered point action-cost increment, the score is
\begin{equation}
	S_i=\widehat{\Delta J}_i+2U\langle|q_i-q_0|\rangle+\pi_i,
	\qquad S_0=0,\label{eq:score}
\end{equation}
where $\pi_i=10^{-6}\,\mathrm N^2[(r_i-r_0)/(0.0002\,\mathrm m)]^2$ uses the \emph{mapped native target}, not the raw requested offset or the applied trajectory. CP uses $U=0$, DU uses Eq.~\eqref{eq:radius}, and FU uses $U=0.0025$ N. The adaptive algorithms are matched; after different actions, their histories and parameters can diverge.

Before independent testing, we chose 2.5~mN as a coarse engineering value, approximately twice the common feedback branch's mean 0--300-ms force-prediction RMSE of 1.223~mN across 16 conditions in an earlier development audit. This choice carries no assigned coverage probability. The larger dynamic radii reported in Section~\ref{sec:uncertainty-penalty} mean that the comparison varies both the magnitude and the time dependence of the penalty.

\subsection{Conditional interpretation of the empirical penalty}
\label{sec:conditional-penalty}
Let $\bar q_i=q_i-\widehat b$ denote the bias-corrected filtered prediction. If $F_{i,\mathrm{true}}=\bar q_i+\epsilon$ and $F_{0,\mathrm{true}}=\bar q_0+\epsilon$, with the \emph{same} additive future error $\epsilon(t)$, then
\begin{align}
	\Delta J_{\mathrm{true}}-\Delta J_{\mathrm{pred}}
	&=2\langle\epsilon(\bar q_i-\bar q_0)\rangle
	=2\langle\epsilon(q_i-q_0)\rangle,\\
	|\Delta J_{\mathrm{true}}-\Delta J_{\mathrm{pred}}|
	&\leq2U\langle|q_i-q_0|\rangle\quad\text{if }|\epsilon(t)|\leq U .\label{eq:conditionalbound}
\end{align}
The squared common-error term cancels. This explains the score's worst-case form under explicit assumptions. The implemented raw replay RMS statistic has not been shown to satisfy that amplitude bound in the filtered candidate domain. This derivation therefore provides neither probabilistic coverage nor a safety result.

Shared variance cancels in an expected cost difference only under the corresponding conditional assumptions. Supplement~\ref{sec:s_identities} gives the mean/covariance identities and the fixed-trajectory correction identity. In the implemented rollout, correction also changes feedback and future references; these identities alone do not predict its closed-loop benefit.

\begin{table}[!htb]\centering
	\caption{New independent physical-configuration roster. Times are relative to TRACK start. The T3 bias is active on the predeclared interval [5.2,26.5) s; bounded observation noise is additionally $\pm1$ mN. Both T0 and T3 are evaluated for each physical configuration.}\label{tab:parents}
	\resizebox{\linewidth}{!}{%
	\begin{tabular}{@{}lrrrrll@{}}\toprule
		Physical configuration & Initial $K$ & Final $K$ & Event start & Ramp duration & Tangential path & T3 bias\\
		& (N/m) & (N/m) & (s) & (s) & & (mN)\\\midrule
		Step hardening & 537 & 688 & 9.683 & 0 & Moving & +15\\
		Ramp hardening & 617 & 776 & 10.947 & 2.917 & Fixed & $-15$\\
		Step softening & 768 & 559 & 11.219 & 0 & Fixed & $-15$\\
		Ramp softening & 749 & 603 & 12.581 & 3.137 & Moving & +15\\\bottomrule
	\end{tabular}%
	}
\end{table}

\begin{table}[htbp]\centering
	\caption{Five policies under the same controller and execution authority. ``Ready'' is numerical data support, not calibrated confidence.}\label{tab:policies}
	\begin{tabularx}{\textwidth}{@{}lclXX@{}}\toprule
		Policy & Scoring weights & Radius & Predictive-use condition & Fallback\\\midrule
		FB & -- & -- & No candidate optimization & Corrected feedback; uncorrected feedback if bias unavailable\\
		FP & Frozen $w_0$ & 0 & Current valid bias, 20/100-ms history, valid baseline forecast & Common feedback and native priorities\\
		CP & Online $w$ & 0 & FP conditions plus one matured 300-ms label & Same\\
		DU & Online $w$ & $2\max_h\sqrt{s_h}$ & Same as CP & Same\\
		FU & Online $w$ & 2.5 mN & Same as CP & Same\\\bottomrule
	\end{tabularx}
	\par\smallskip\raggedright All rows retain the original PI/impedance, $\pm0.20$-mm residual, 0.40-mm/s slew, 750-ms lease, common priority protection, 100-ms management and 300-ms optimization schedule. FP's diagnostic sidecar may update, but its forecasts explicitly use $w_0$.
\end{table}

\section{EXPERIMENTAL DESIGN}
\subsection{Frozen development and independent physical environments}
The experiment has two parts. The archive term \emph{parent} denotes one physical configuration, including its stiffness schedule, contact setup, and trajectory. Development uses four previously observed physical configurations, each under clean and biased observation, giving eight same-state captures. Nine native candidate branches and one repeat are executed from each capture, for 80 short branches. Two full historical parity runs and eight source runs give ten development full trajectories. This development evidence validates causal state restoration, action execution, and prediction ranking before the independent cohort is evaluated.

The full-policy comparison uses four newly registered physical configurations, one for each combination of hardening/softening and step/ramp. Each is run under two observation conditions and all five policies, giving 40 full runs. The new configuration identities differ in physical parameters and schedules, not merely in random seed. The complete roster, code, coefficients, metrics, and constraints are frozen before these runs. Table~\ref{tab:parents} lists the physical settings. No independent outcome is used to choose model coefficients, radius constants, decision thresholds, or a replacement configuration.

The clean condition is denoted T0 and the registered biased condition T3. They are paired observations of the same physical configuration, not independent physical samples. All runs retain 32 s of TRACK and 8 s of EXIT. The environment schedule and true stiffness are available to the simulator and offline evaluator only. A ground-truth event clock may define a reporting window, but it is not supplied to the controller to trigger a decision.

\subsection{Matched policies and attribution}
Five policies are compared (Table~\ref{tab:policies}): corrected feedback (FB), the frozen point predictor (FP), the causally adapted point predictor (CP), the adapted predictor with dynamic radius (DU), and the adapted predictor with fixed radius (FU). FB uses Eq.~\eqref{eq:feedback} at the same legal management opportunities. FP and CP differ in whether the four discrepancy coefficients remain frozen or adapt from matured observations. CP, DU, and FU share the adaptation rule; their action scores differ only in the radius. All methods retain the same underlying PI, impedance, observation-bias correction, candidate permissions, lease, command timing, and protection logic.

The principal attribution contrasts are CP--FB (predictive compensation beyond the common feedback), CP--FP (increment of the causal-correction policy), DU--CP (increment of dynamic uncertainty penalization), and DU--FU (comparison with fixed conservatism). The adaptive methods require a matured 300-ms history before predictive use and otherwise fall back to feedback; FP does not have this new readiness requirement. Thus CP--FP measures the correction policy including its readiness/fallback behavior, not an isolated intervention on coefficient values. DU--FU also changes the typical penalty magnitude, so it does not isolate the informational value of time variation alone. The common bias estimator and fixed execution opportunities prevent those shared features from being credited to uncertainty.

At TRACK start, FP and CP both lacked the continuous contact history required for replay. Both fell back again at 31.8~s because the 300-ms forecast extended beyond TRACK end at 32~s. CP also fell back at 0.3~s in each of the eight runs. Relative to TRACK start, the first eligible anchor had measurement time 0.2~s, and its 300-ms label was measured at 0.5~s and available at 0.5005~s. CP first scored candidates at the 0.6-s opportunity. At 0.3~s, FP scored its menu and selected the same native command and target as CP's feedback fallback in all eight paired runs.

\subsection{Costs, statistical unit, and engineering scale}
For a registered half-open interval $W=[t_0,t_1)$, the primary physical score is
\begin{equation}
	J(W)=\frac{1}{|W|}\sum_k |[s_k,t_k)\cap W|
	(F_{\mathrm{true},f,k}-1\,\mathrm N)^2 .
\end{equation}
Here $[s_k,t_k)$ is the physical interval of length 0.0005 s associated with the logged step-end value. Intersecting each interval with $W$ retains the exact frozen boundary weighting. The force is the filtered true contact force, not the biased observation used by the controller. The principal transition interval begins at the true registered event start and ends 2 s after the event finishes. A step therefore gives a 2-s interval; a ramp includes its entire registered duration plus 2 s. The 32-s TRACK, first 4 s after event onset, and last 2 s of TRACK are secondary windows. The differing principal-window lengths are preserved from the frozen protocol rather than selected after viewing a response.

T0 and T3 costs are averaged within each physical configuration, then the four configurations receive equal weight. Reported aggregate root-mean-square error is the square root of aggregate mean-square error (MSE), not the mean of the individual roots. Leave-one-parent-out summaries are descriptive sensitivity calculations, not trained cross-validation models or significance tests. Four independent physical configurations are insufficient for a broad population claim.

The historical engineering reference scale $1.36\times10^{-4}$ N$^2$ is retained for interpreting cost differences. Continuous effects below this scale are neither rounded to zero nor declared nonexistent. Raw force peaks, contact loss, and computation time are reported separately. Bounded execution and absence of observed failures do not establish a formal force guarantee.

The reference controller in an earlier protocol had a full-trajectory RMSE of 32.711~mN. Using 33~mN as the reference level, that protocol chose a 2~mN improvement, equivalent to 0.2\% of the 1~N force target, as an engineering scale. A reduction from 35 to 33~mN gives an MSE reduction of $(0.035^2-0.033^2)\,\mathrm{N}^2=1.36\times10^{-4}\,\mathrm{N}^2$. The RMSE change corresponding to this MSE difference depends on the operating level.

\subsection{Integrity and treatment checks}
Source-state restoration, deterministic repeats and scoring support are checked before analysis. Formal completion requires all 40 full-policy runs; the 80 development branches remain separate. Further details of the integrity and treatment
checks are given in Supplement~\ref{sec:s_integrity}.

\section{RESULTS}
\subsection{Prediction improves without changing the development choice}
\begin{figure}[htbp]
	\centering
	\includegraphics[width=\linewidth,height=0.26\textheight,keepaspectratio]
	{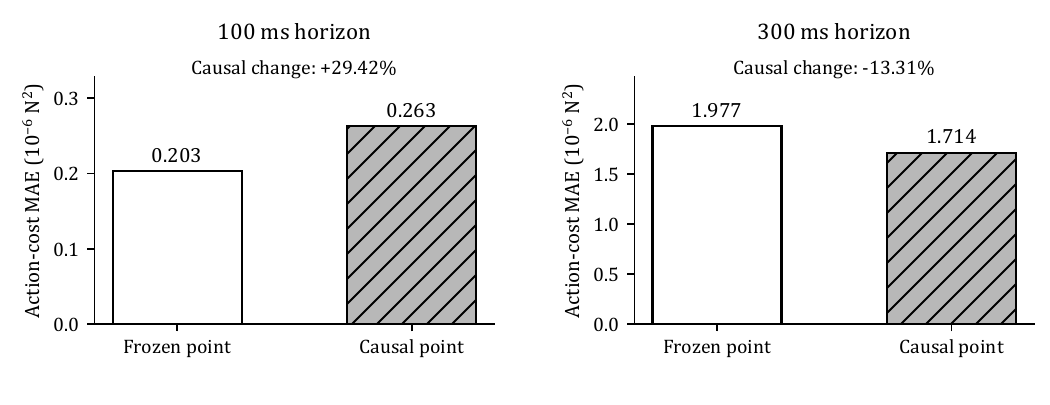}
	\caption{Same-state development prediction error. The causal correction improves 300-ms action-cost prediction but worsens its 100-ms counterpart. These continuous changes do not change the selected action in the eight captures. Development outcomes are separate from the independent full-policy cohort.}
	\label{fig:prediction}
\end{figure}

The same-state development test verifies 80 complete candidate/repeat branches from eight captures. The causal correction reduces the mean absolute error of the predicted candidate-minus-feedback 300-ms cost difference from $1.97655\times10^{-6}$ to $1.71353\times10^{-6}$ N$^2$, an improvement of 13.31\%. Force-prediction root-mean-square error at that horizon decreases from 0.9124 to 0.6376 mN. At 100 ms, however, action-cost mean absolute error increases from $2.02929\times10^{-7}$ to $2.62634\times10^{-7}$ N$^2$, despite a smaller force-prediction error. Prediction improvement is therefore horizon- and metric-dependent (Fig.~\ref{fig:prediction}). The action-cost MAE compares the predicted candidate-minus-feedback difference, scored from bias-corrected filtered forecasts, with the difference obtained from true filtered-force branch labels. Valid nonbaseline native candidates are averaged within a capture before observation-condition and physical-configuration aggregation. It is not the raw replay error used to fit $w$.

All four predictive methods select the same action at the eight sealed development captures. Their mean realized 300-ms action-cost increment relative to feedback is $-6.87775\times10^{-7}$ N$^2$, with physically separated improving selections supported by three physical configurations. This establishes that the forecast can identify executable improvements in the sampled states; it does not show that the new correction or uncertainty radius improves selection at those states. Counting identical or physically equivalent alternatives as successful direction predictions would exaggerate this evidence.

\subsection{Independent force-tracking performance}
\begin{figure}[htbp]
	\centering
	\includegraphics[width=\linewidth,height=0.28\textheight,keepaspectratio]
	{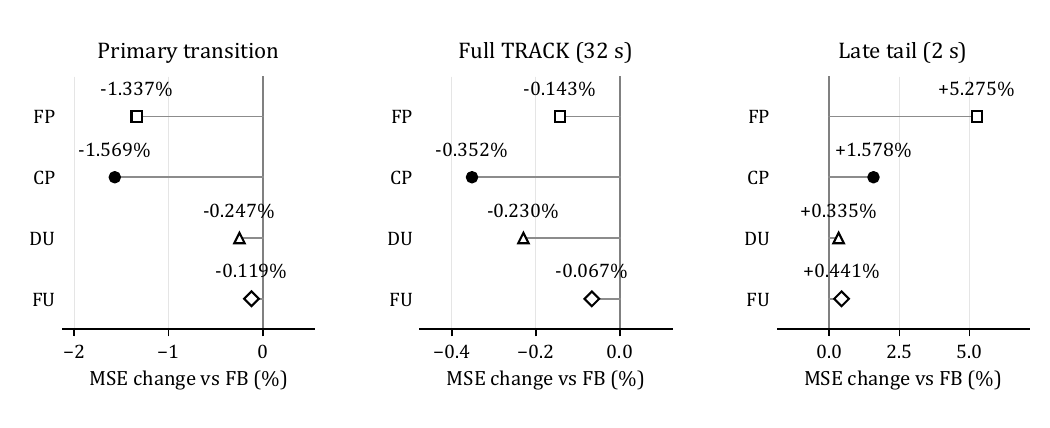}
	\caption{Relative MSE change from corrected feedback: $100(J_{\rm policy}-J_{\rm FB})/J_{\rm FB}$. MSE is aggregated equally by physical configuration before taking each ratio; negative values are better. All three frozen windows are retained. Absolute MSE and primary RMSE appear in Table~\ref{tab:performance}.}
	\label{fig:costs}
\end{figure}

Table~\ref{tab:performance} reports configuration-equal costs, while Figure~\ref{fig:costs} summarizes the relative MSE changes across the three evaluation windows. Corrected feedback gives a transition MSE of $1.73672\times10^{-3}$ N$^2$, or 41.674 mN RMSE. The causal point policy reduces this to $1.70947\times10^{-3}$ N$^2$, or 41.346 mN: a 1.569\% relative reduction. The full-TRACK reduction is 0.352\%. The same policy increases the late-tail MSE by 1.57845\%, revealing a performance tradeoff that a transition-only comparison would miss.

\begin{table}[htbp]\centering
	\caption{Independent cohort: four physical configurations, paired T0/T3, equal-configuration aggregation. Primary intervals include the event duration plus 2 s; late tail is the last 2 s of TRACK.}\label{tab:performance}
	\begin{tabular}{@{}lrrrr@{}}\toprule
		& Primary MSE & Primary RMSE & TRACK MSE & Late-tail MSE\\
		Policy & ($10^{-3}$ N$^2$) & (mN) & ($10^{-3}$ N$^2$) & ($10^{-3}$ N$^2$)\\\midrule
		FB & 1.736719 & 41.674 & 0.866231 & 0.183042\\
		FP & 1.713499 & 41.394 & 0.864996 & 0.192696\\
		CP & 1.709467 & 41.346 & 0.863184 & 0.185931\\
		DU & 1.732427 & 41.622 & 0.864243 & 0.183654\\
		FU & 1.734651 & 41.649 & 0.865652 & 0.183848\\
		\bottomrule\end{tabular}
	\par\smallskip\raggedright FP fell back to feedback at 16/856 scheduled prediction opportunities. CP, DU and FU each fell back at 24/856. All four policies scored the menu at every primary-window opportunity (0/94 fallbacks per policy). Selecting feedback after scoring counts as a predictive decision.
	
\end{table}

Relative to the previous frozen point model, the causal correction reduces transition MSE by $4.03189\times10^{-6}$ N$^2$ (0.235\%), TRACK MSE by $1.81162\times10^{-6}$ N$^2$ (0.209\%), and tail MSE by $6.76543\times10^{-6}$ N$^2$ (3.511\%). These are measured increments over a stronger comparator than the original feedback policy. They are small, and all new principal configuration-level contrasts remain below the retained engineering reference scale.

\begin{figure}[htbp]
	\centering
	\includegraphics[width=\linewidth,height=0.35\textheight,keepaspectratio]
	{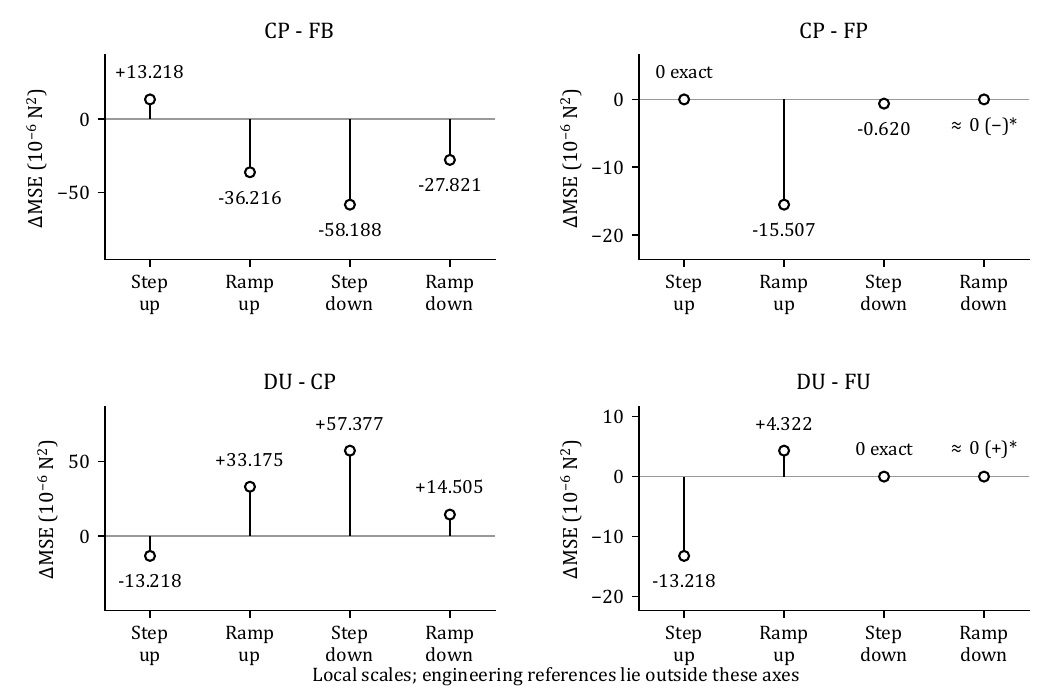}
	\caption{Configuration-level primary-MSE contrasts on local scales; negative values favor the first policy. All four configurations and contrasts are retained. The frozen $\pm1.36\times10^{-4}$ N$^2$ engineering reference lies outside these local ranges; Supplement~\ref{sec:s_figures} retains the full-scale view. Exact equality is labelled \texttt{0 exact}; $\approx0$ with an asterisk denotes a signed, strictly nonzero value below the displayed scale. Exact contrasts are retained in Supplementary Table~\ref{tab:s_effects}.}
	\label{fig:parent}
\end{figure}

The family-level result is not uniform. CP improves the principal cost relative to FB in ramp hardening, step softening, and ramp softening, and worsens it in step hardening (Fig.~\ref{fig:parent}). The relative reduction in ramp hardening is approximately 73.4\%, but that configuration's feedback cost is much smaller than those of the other configurations. The associated absolute change is only $3.62\times10^{-5}$ N$^2$. The percentage should therefore not be used as a representative headline for the entire cohort.

\subsection{Two complete-trajectory examples}
\begin{figure}[!htb]
	\centering
	\includegraphics[width=\linewidth,height=0.55\textheight,keepaspectratio]
	{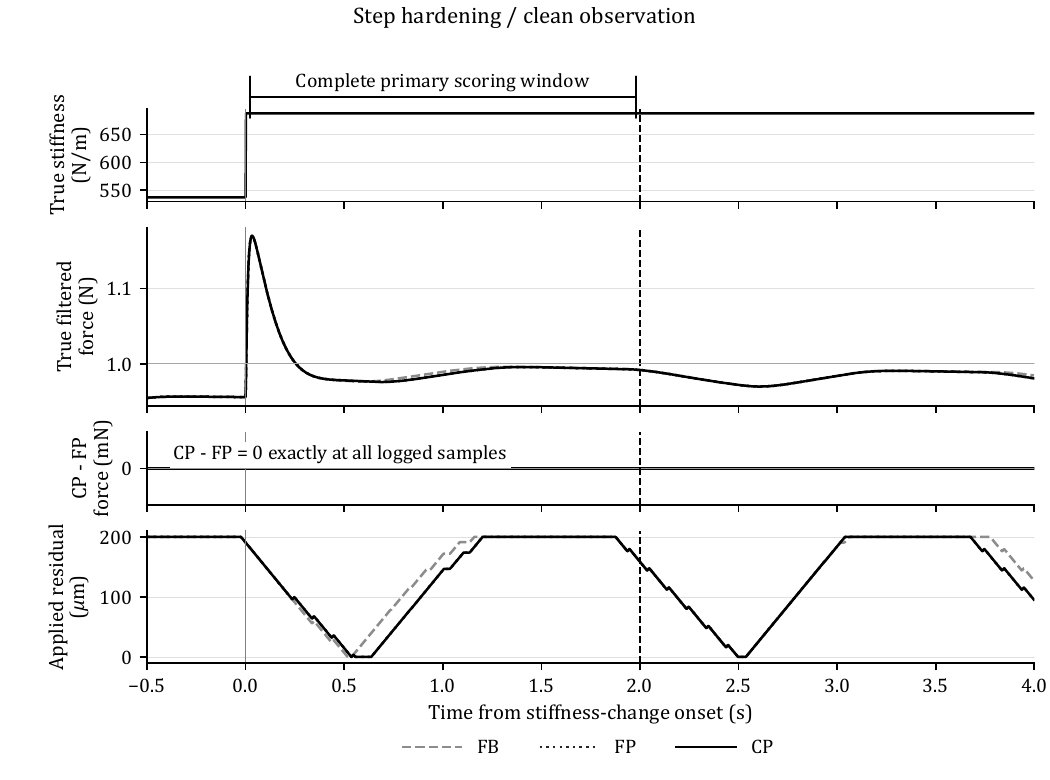}
	\caption{Complete-run step hardening under clean observation. Each policy follows its own history before and after the event; this is not a matched-state branch. The panels retain true stiffness for offline context, true filtered force, the explicit CP--FP force difference, and actual residual. PI histories are retained in Supplement~\ref{sec:s_figures}. The CP--FP zero in this displayed case is verified from the logs. The event clock is not an online policy input.}
	\label{fig:stepcase}
\end{figure}

\begin{figure}[!htb]
	\centering
	\includegraphics[width=\linewidth,height=0.55\textheight,keepaspectratio]
	{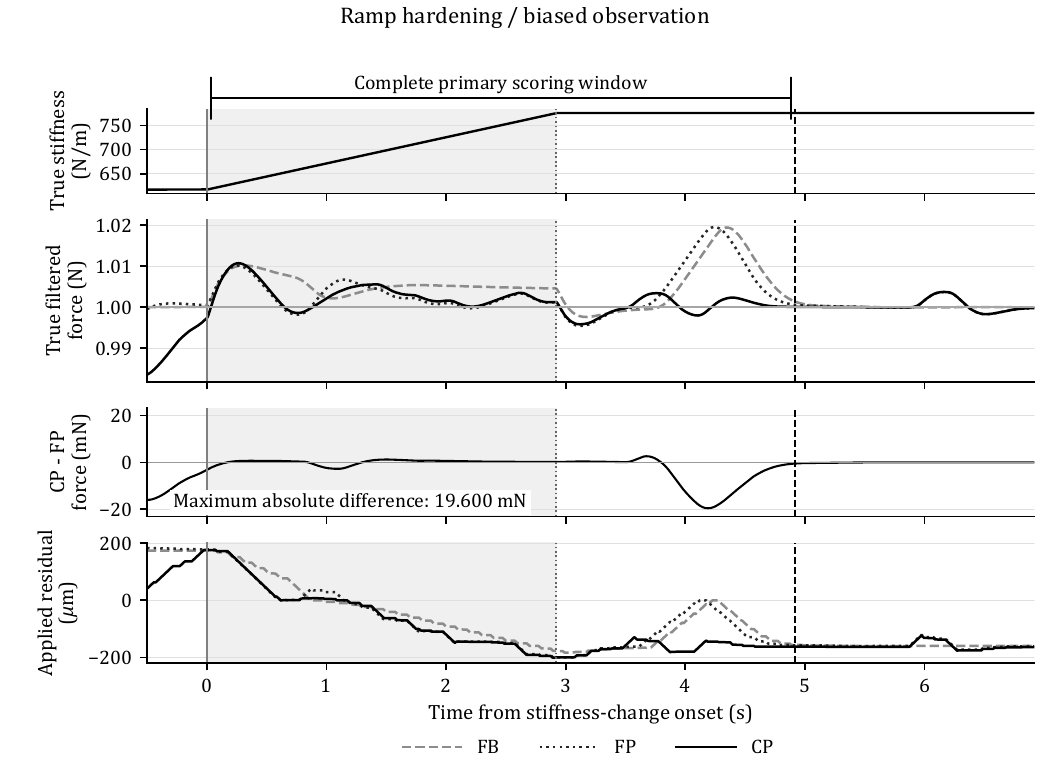}
	\caption{Complete-run ramp hardening under biased observation. This configuration supplies most of the causal point method's increment over the frozen point model. An explicit CP--FP difference panel resolves the small force difference. The ramp interval and the complete primary interval (ending 2 s later) are marked separately. Event-relative curves do not replace the full-cohort comparison.}
	\label{fig:rampcase}
\end{figure}

Figures~\ref{fig:stepcase} and~\ref{fig:rampcase} show a degrading and an improving example from the independent cohort. In step hardening under T0, the causal point policy does not improve the frozen point policy; the predictive methods still incur a larger principal cost than corrected feedback. In ramp hardening under T3, the causal point method improves the principal force-tracking response and contributes most of its aggregate increment over the frozen point model. The applied-residual traces show different complete closed-loop histories; the paired PI-integral panels are retained in Supplement~\ref{sec:s_figures}. These observations do not isolate an independent PI contribution.

These figures are from full runs beginning from the registered initial setup. They are not the same-state 300-ms candidate branches: by event onset, the policies can already have different PI and residual histories. Therefore the visual temporal association is not an isolated mediation experiment on one residual command. Formal comparisons use the complete predeclared windows and parent aggregation. The figures are drawn from original physical logs with 2-ms display decimation; numerical costs retain the original 0.5-ms interval weights.

\subsection{Uncertainty penalty and fixed conservatism}
\label{sec:uncertainty-penalty}
DU has a principal cost of $1.73243\times10^{-3}$ N$^2$, which is 1.343\% worse than CP. It also increases TRACK cost by 0.123\%, although its tail cost is 1.22452\% lower than CP. Thus the dynamic radius trades some transient performance for a more conservative trajectory; it does not improve all tracking objectives.

DU slightly outperforms FU in the configuration-equal principal metric, by $2.22386\times10^{-6}$ N$^2$ (0.128\%). This advantage is concentrated in step hardening. Excluding that configuration reverses the contrast to a $1.44078\times10^{-6}$ N$^2$ worsening. The result therefore does not establish a stable benefit of dynamically estimating uncertainty over a fixed conservative radius.

Within DU's own recorded states, rescoring with zero, dynamic, and fixed radius selects a nonbaseline action at approximately 40.99\%, 6.01\%, and 11.18\% of opportunities, respectively. The dynamic and point choices differ at 36.06\% of those opportunities. These are same-record decision diagnostics, not extra closed-loop trials. They show that the uncertainty term is active and strongly suppresses departures from feedback; the negative control result cannot be explained by a radius that is never used.

The mean dynamic radius grows from approximately 5.54 mN before the event to 43.25 mN in the first 2 s after event completion, and remains about 18.65 mN later. The fixed comparator is 2.5 mN. A plausible mechanism is that large transition errors, retained through the 5-s forgetting horizon, make the dynamic policy reluctant to exploit useful local compensation. This explanation is consistent with the logs but does not separately identify the effect of forgetting time, horizon aggregation, and action sensitivity. No parameter is retuned on these independent results.

\subsection{Configuration robustness and observation condition}
Removing any one configuration leaves CP better than FB in aggregate principal cost, with leave-one-parent-out differences between $-4.07\times10^{-5}$ and $-1.69\times10^{-5}$ N$^2$. CP--FP is also negative under all four omissions, but 96.15\% of the full-cohort increment is contributed by the ramp-hardening configuration. When that configuration is omitted, the gain falls to approximately $2.07\times10^{-7}$ N$^2$. The sign consistency therefore should not be confused with a large or evenly distributed adaptation benefit.

The DU--CP contrast remains adverse under every configuration omission, between $1.15\times10^{-5}$ and $3.50\times10^{-5}$ N$^2$. This is stronger evidence against the tested dynamic penalty than the small average DU--FU advantage is evidence in its favor. There are only four physical configurations, so these sensitivity checks describe the available cohort rather than estimate a universal effect.

CP--FB improves principal cost by approximately 0.755\% under T0 and 2.345\% under T3. CP--FP is almost zero under T0 and approximately $-8.06\times10^{-6}$ N$^2$ under T3. This locates the added adaptation benefit primarily in the biased-observation conditions of the present cohort. It does not isolate bias as the sole cause: event family, path, and the sign of the registered bias also differ across configurations.

\subsection{Forecast mismatch, constraints, and computation}
\label{sec:forecast-computation}
Matured full-policy forecasts show that adaptation does not eliminate uncertainty about future environmental evolution. The selected 300-ms cost-prediction error decreases in post-event recovery, but increases during an ongoing ramp in the corresponding phase aggregate. Forecasts that cross an unannounced event remain especially inaccurate. Such errors cannot be repaired before the relevant observation arrives; they are reported as a causal limitation rather than hidden by an offline stiffness schedule.

Every policy has the same full-TRACK raw-force peak, 1.20452~N, and zero observed contact-loss duration. The retained 2-N engineering guard and command/reference constraints remain in effect. The shared peak does not show a new peak-force advantage for the predictive policy, nor do these runs establish safety beyond the tested simulation conditions.

The largest measured management/selection-operation durations are 0.382, 1.110, 1.714, 1.419, and 1.154 ms for FB, FP, CP, DU, and FU, respectively. The numbers of these calls exceeding 1 ms are 0, 1, 10, 10, and 16. These measurements use the recorded 100-ms management scope, including feedback-only calls, rather than isolated optimizer timing; they concern the test workstation, not an independently scheduled hard-real-time controller. A deployment claim at a guaranteed 1-kHz deadline would require separate scheduling and worst-case timing validation.

The simulations ran on an AMD Ryzen 9 8945HX workstation under 64-bit Windows. The C++ executable was built in Release mode with MSVC 19.50.35717 and used MuJoCo 3.6.0 and ONNX Runtime 1.22.1. The recorded management/selection segment includes anchor creation on eligible management ticks. A separate timer covers the 1-kHz observation path, including replay advancement and fitting when labels mature. FP also ran this path for diagnostics while scoring actions with frozen weights, so the difference between the observed FP and CP management times does not isolate the cost of online fitting.

\section{DISCUSSION}
\subsection{Limited point-policy gains and their attribution}
RQ1 receives a qualified positive answer for the causal point policy: the measured primary-cost increment over feedback is small, the additional gain over frozen prediction is concentrated, and late-tail tracking becomes worse than feedback. Development prediction improves at 300 ms without changing selection, while its 100-ms counterpart degrades. Better forecast fit and better action choice therefore remain distinct outcomes.

The implemented correction policy includes its readiness/fallback rule. The shared bias correction and feedback continuation have no separate control ablation in this cohort. The offline filtered-target prior and online raw-target correction also have different objectives, as specified in Supplement~\ref{sec:s_identification}. Their numerical compatibility does not prove that one is a consistently initialized estimator of the other's target.

On the 1~N task, CP reduced the configuration-equal primary-window RMSE by 0.328~mN relative to FB and by 0.049~mN relative to FP. With FB as the common baseline, FP achieved 85.2\% of the primary-window MSE reduction achieved by CP. The additional benefit was concentrated: in the biased ramp-hardening case in Fig.~\ref{fig:rampcase}, primary-window RMSE was 7.241~mN for FB, 6.590~mN for FP and 3.525~mN for CP. Across configurations, CP's late-tail MSE was 1.58\% higher than FB's. Using CP for selection requires storing anchors, tracking label maturity, replaying executed references and updating the fit online. Given the shared timing setup in Section~\ref{sec:forecast-computation}, the practical case for CP depends on how much the gain in cases such as Fig.~\ref{fig:rampcase} matters for the intended task.

\subsection{Replay uncertainty is not action risk}
The dynamic penalty changes decisions but worsens primary tracking relative to the causal point policy. Its small advantage over fixed conservatism disappears when the favorable configuration is omitted. A plausible explanation is persistent large replay errors suppressing departures from feedback after a transition. The data do not separately identify the contributions of forgetting time, horizon aggregation, and penalty magnitude.

The conditional identities in Section~\ref{sec:conditional-penalty} explain the form of a common-error penalty, not the sign of the measured control effect. Executed-reference replay error is distinct from forward error under an unexecuted candidate. Moreover, a raw-domain empirical radius is used in a filtered-force score without an established domain-to-domain bound. Thus the experiment tests a particular conservative heuristic; it does not validate a calibrated action-risk distribution or a neural-belief contribution.

\subsection{Scope and next discriminating question}
Only four new physical configurations, deterministic simulation physics, a fixed 1-N target, and a small residual range are evaluated. T0/T3 are paired observation conditions, not additional independent environments. The simulated platform state and robot model supply quantities that require sensing or model validation on hardware. Joint-torque and friction uncertainty can contaminate sensorless force estimates \cite{Shim2024}. Measured selection times do not constitute a hard-real-time scheduling result. The present study establishes neither formal force safety nor independent neural-belief benefit.

Online selection changes the normal position reference while the force PI and Cartesian impedance loops remain active. During hardening, the same additional indentation can produce a larger force increment, and a residual that persists as the PI compensates can increase overshoot or lead to repeated corrections. During softening, excessive retraction can reduce the margin for maintaining contact. The governor limits residual magnitude and slew rate and requires withdrawal before reversal. The force PI blocks an integral increment that would drive its penetration request farther into saturation or increase the gap between its target and its rate-limited output. All 40 runs completed without recorded contact loss. A stability or passivity guarantee under arbitrary stiffness changes would require a separate analysis.

A next discriminating study would separate raw-to-filtered correction consistency from uncertainty in the \emph{difference} between candidate and feedback outcomes, with task-relevant tolerances fixed beforehand. It would retain the point comparator, fixed conservatism, and identical authority. Such a study is proposed, not executed here; the present negative radius result and limited point-policy gains remain unchanged.

\section{CONCLUSION}
Execution-aligned candidate prediction and an arrived-only four-parameter correction produced limited control gains under unchanged residual authority. For RQ1, the causal point policy improved 300-ms action-cost prediction and primary force MSE relative to corrected feedback, but did not change development selections. Its extra gain over frozen prediction was concentrated in one configuration, included readiness/fallback effects, and coexisted with a late-tail tradeoff. These results support the evaluated correction policy, not an attribution of every gain to online coefficient learning.

For RQ2, the dynamic empirical replay-error penalty worsened primary tracking relative to the same point method. Its small average advantage over fixed conservatism disappeared when the favorable configuration was omitted. The tested radius therefore did not establish additional control value beyond those comparators. Offline and online fitting targets remain different, and raw replay error has no established bound in the filtered counterfactual domain. The work supplies a bounded, executable prediction method and matched positive and negative findings; calibrated belief-dependent decision value, formal safety, hardware transfer and hard-real-time operation remain unestablished.

\bibliographystyle{IEEEtran}
\bibliography{references}

\input{supplement.tex}

\end{document}

%% file: supplement.tex

\clearpage 
\begingroup
\setlength{\emergencystretch}{1em}
\setcounter{section}{0}
\setcounter{subsection}{0}
\setcounter{equation}{0}
\setcounter{table}{0}
\setcounter{figure}{0}
\renewcommand{\thesection}{S\arabic{section}}
\renewcommand{\thesubsection}{\thesection.\arabic{subsection}}
\renewcommand{\theequation}{S\arabic{equation}}
\renewcommand{\thetable}{S\arabic{table}}
\renewcommand{\thefigure}{S\arabic{figure}}
\renewcommand{\theHsection}{supp.\arabic{section}}
\renewcommand{\theHsubsection}{\theHsection.\arabic{subsection}}
\renewcommand{\theHequation}{supp.\arabic{equation}}
\renewcommand{\theHtable}{supp.\arabic{table}}
\renewcommand{\theHfigure}{supp.\arabic{figure}}

\section*{Supplementary Material}

\section{Observation implementation and signal provenance}
\label{sec:s_observation}
This supplement provides detailed implementation information supporting the main manuscript. Equations and tables are numbered independently of those in the main manuscript.

\subsection{Momentum reconstruction and bias initialization}
\label{sec:s_momentum}
A generalized-momentum observer provides an independent estimate of external joint loading, which is mapped through the transpose of the current 6-by-7 spatial Jacobian to a six-dimensional end-effector wrench. The resulting 7-by-6 inverse problem uses a one-sided Jacobi singular-value decomposition, a 0.1-m angular-row length scale, and a relative singular-value cutoff of $10^{-10}$. The normal-identifiability check is retained. Its normal component is used to estimate the bias on the downstream force-control observation path. The term ``independent'' refers to the observation path: this estimate is not computed by subtracting simulated true force from the measured force. It still depends on the robot model, joint state, and observer dynamics. The two errors are not assumed statistically independent, and real-sensor bias calibration is not established.

The actual discrete observer, at $\Delta t=1$ ms with gain $k_o=40$ s$^{-1}$, is
\begin{align}
 p_k&=M(q_k)\dot q_k,\\
 z_k&=z_{k-1}+\Delta t(\tau_{\mathrm{known},k}-\beta_k+r_{k-1}),\\
 r_k&=k_o(p_k-z_k),\quad
 \beta_k=q_{\mathrm{bias},k}-\dot M_k\dot q_k .\label{eq:s_momentum}
\end{align}
Here $z_0=p_0$, $r_0=0$, with no first-sample integration. The batch uses applied generalized and actuator torques plus modeled passive joint forces for $\tau_{\mathrm{known}}$. The simulator's bias term includes gravity and Coriolis/centrifugal terms. The product $\dot M\dot q$ is evaluated by a centered model directional difference at $q\pm10^{-4}\mathrm{s}\,\dot q$, not future measured states. Registered observer torque/velocity noise, delay, torque bias and viscous/Coulomb mismatch are zero in this batch. Invalid update timing does not advance the observer. These are idealized model inputs, not a hardware torque-sensing validation.

For the world-frame Jacobian $J=[J_v;J_\omega]$, the reconstruction solves with $A=[J_v^\top,0.1J_\omega^\top]$. If $g$ is the world-$+Z$ force row of $A^+$, the bias chain uses $\widehat F_{\mathrm{mom}}=g r$ and requires $\|gA-e_z^\top\|_2\leq10^{-9}$. Positive contact force acts upward on the robot, whereas positive residual compression points along world $-Z$. Failed identifiability disables bias use and invokes uncorrected-feedback fallback; nonconvergent reconstruction or required nonfinite inputs cause an explicit error. The separately logged scalar normal projection is not substituted for this six-dimensional reconstruction.

The coefficient-0.04 observed-force low pass follows the registered zero initialization, and the full filter state is retained in checkpoints. At that first sample $\widehat b=b_{\mathrm{raw}}$; the bias recurrence in main-text Eq.~\eqref{eq:bias} then applies to subsequent samples. Residual decisions use the corrected feedback force $F_c=F_{o,f}-\widehat b$, where $F_{o,f}$ is the force signal available on the residual feedback path. The downstream target is the error of this filtered control observation, not an instantaneous ground-truth sensor bias. The forecast of $\widehat b$ holds the latest arrived $b_{\mathrm{raw}}$ and advances the same smoothing recurrence. Future true force, future bias values, and the time of a bias event are not inputs.

\par\noindent\begin{minipage}{\linewidth}
\subsection{Full signal and clock definitions}
\label{sec:s_signals}
\centering\footnotesize
\setlength{\tabcolsep}{4pt}
\captionsetup{hypcap=false}
\captionof{table}{Signal definitions and clocks. All forces are in N. $M$ denotes a measurement timestamp, $D=M+0.5$ ms its decision availability. ``Raw'' precedes the retained control averaging/filter chain.}\label{tab:s_signals}
\begin{tabularx}{\linewidth}{@{}l>{\raggedright\arraybackslash}X>{\raggedright\arraybackslash}X@{}}\toprule
Signal & Definition / source / domain & Clock and use\\\midrule
$F_o$ & Observed raw normal contact force, including registered observation perturbation & 0.5-ms acquisition; 1-ms arrived packets, replay target\\
$F_{o,f}$ & Original averaging queue plus 10-ms low-pass output of $F_o$ & Retained control filter; real PI/protection and residual feedback\\
$\overline F_o$ & Separate observed-force low pass, coefficient 0.04, first output zero & Arrived 1-ms observer/bias chain only\\
$\widehat F_{\mathrm{mom}}$ & Normal component of model-based momentum wrench reconstruction & Arrived 1-ms estimate; no true-force subtraction\\
$b_{\mathrm{raw}},\widehat b$ & $\overline F_o-\widehat F_{\mathrm{mom}}$ and its coefficient-$1/11$ low pass & Arrived 1-ms bias; forecast holds current $b_{\mathrm{raw}}$\\
$F_c$ & $F_{o,f}-\widehat b$ & Residual feedback/selection; does not replace real PI input\\
$F_{\mathrm{base}}$ & Raw mechanical-model prediction, anchored to observed force & 0.5-ms integration; past replay or future candidate context stated separately\\
$x^\top w$ & Common raw-force correction with dimensionless coefficients & Added before predicted control averaging and filtering\\
$q_i$ & Filtered observed-force forecast after candidate mechanics and raw correction & 600 forecast samples; $q_i-\widehat b$ enters cost\\
$e^{\mathrm{replay}}$ & Raw observed minus base replay minus sealed correction & Matured 20/100/300-ms labels; fit/radius diagnostics\\
$e^{\mathrm{forecast}}$ & Forward forecast minus later force in its explicitly declared domain & Decision-frozen forecast; offline development uses true filtered branch labels\\
$U$ & Twice the maximum horizon RMS of raw sealed replay error & Updated only at maturity, held in rollout; heuristic score penalty\\
$F_{\mathrm{true},f}$ & Unperturbed simulated contact force through scoring filter & Offline 0.5-ms physical score only; never an online fit target\\\bottomrule
\end{tabularx}
\end{minipage}\par\medskip

\par\noindent\begin{minipage}{\linewidth}
\subsection{Complete online input provenance}
\label{sec:s_inputs}
\centering\footnotesize
\setlength{\tabcolsep}{4pt}
\captionsetup{hypcap=false}
\captionof{table}{Online input provenance in the executed simulation. Simulator-accessible current state is not evidence of equivalent hardware sensing.}\label{tab:s_inputs}
\begin{tabularx}{\linewidth}{@{}>{\raggedright\arraybackslash}p{0.25\linewidth}>{\raggedright\arraybackslash}X>{\raggedright\arraybackslash}X@{}}\toprule
Input & Executed source & Deployment qualification\\\midrule
Observed force & Current MuJoCo contact output with registered T0/T3 observation perturbation & Simulated sensor channel; truth without perturbation used only for scoring\\
Momentum wrench & Robot joint states, known torque and dynamics; Eq.~\eqref{eq:s_momentum}, full Jacobian inverse & Sensitive to torque, friction, model and identifiability errors\\
Platform $y,v,a$ & Signed slide $qpos,qvel,qacc$, relative to fixed spring zero, with registered observation perturbations & Acceleration is direct current MuJoCo state, not noisy-encoder differentiation; real platform sensing remains needed\\
EKF stiffness & Current valid, updated log-stiffness EKF; source time aligned with $M$ & Held in forecast; no future true stiffness or event schedule\\
Normal robot inertia & Current joint configuration and fixed contact-disabled robot mass/Jacobian model; $(J_zM_{\mathrm{arm}}^{-1}J_z^\top)^{-1}$ & Unconstrained apparent inertia, not a measured coupled-contact mass\\
PI, filters, lease, queues & Actual internal controller/governor state, copied before decision & Not reconstructed from future trajectories\\
Recurrent/\allowbreak transformer outputs & Frozen released packets; recurrent packet validity/age enters common priority path & Variance and transformer output are diagnostics, not the tested action-score radius\\\bottomrule
\end{tabularx}
\end{minipage}\par\medskip

\section{Forecast integration and checkpoint state}
\label{sec:s_forecast}
\subsection{Physical intervals and filter timing}
\label{sec:s_timing}
The 600 samples represent physical intervals $[D+k\delta,D+(k+1)\delta)$, $k=0,\ldots,599$, $\delta=0.5$ ms. Stored force rows are right-end values assigned to those intervals; $D+300$ ms has no extra sample weight or new management event. The predictor first propagates the unobserved $M$-to-$D$ half-step using the available state. The first filtered sample is held; filter updates occur on every second physical sample. Later feedback opportunities are at $D+100$ and $D+200$ ms. The correction coefficients, anchor innovation rates, and radius remain fixed throughout these rollouts; the additive correction varies with elapsed time.

\subsection{Complete restoration and treatment fidelity}
\label{sec:s_checkpoint}
For same-state experiments, the simulator's integration state, robot state, contact state, PI integral, filters, governor, lease, command queues, estimator state, inference queue, random state, and online model-correction state are cloned. A repeated branch verifies deterministic replay. Candidate traces must agree before their first permitted execution difference, and actual residual and force differences are checked separately. Requested-target differences alone do not establish physical treatment fidelity. Main-text Figure~\ref{fig:timing} summarizes the arrived-only adaptation sequence.

\section{Complete correction operation and boundary rules}
\label{sec:s_operation}
Main-text Algorithm~\ref{alg:causal} summarizes the implementation as a three-part algorithm. The following list specifies the corresponding execution order in detail.

\begin{enumerate}
\item \textbf{Fresh run:} initialize $w=w_0$, $G=0$, $g=0$; empty anchor/history queues; $s_h=0$, counts $=0$, fit/anchor/maturity times $=-1$; readiness false. A checkpoint branch restores these states, including partially replayed anchors, rather than restarting the fit.
\item \textbf{On each arrived 1-ms packet $(M,\allowbreak D,\allowbreak\mathrm{epoch},\allowbreak\mathrm{id})$:} enforce $D-M=0.5$ ms, epoch/sequence continuity and executed-reference continuity. Push the arrived packet with previous/\allowbreak current actually executed references.
\item If outside TRACK, without contact, or raw observed force is nonfinite/nonpositive: discard pending anchors; retain coefficients, statistics and readiness history. Otherwise advance pending replays by two 0.5-ms RK4 steps under the previous packet's held executed reference; process anchors oldest first, then each registered horizon in order.
\item Compute the raw target $z$ and the error under sealed $w_a$ (main-text Eqs.~\eqref{eq:label}--\eqref{eq:prequential}); update $s_h$ from that untruncated error. Compute the separate innovation under current $w^-$; clip the innovation, update data-only $G,g$, add the nondecaying prior, solve/check, then clip coefficients (main-text Eqs.~\eqref{eq:fitinnovation}--\eqref{eq:update}). Log the sealed error and before/after state.
\item Remove fully matured anchors. On a management opportunity, require valid continuous 20/100-ms history and current valid, updated, finite positive EKF stiffness sourced at $M$ to create a new anchor. Seal the current coefficients and features. Readiness means at least one 300-ms label has matured; it is not a confidence test.
\item Form the immutable decision snapshot. Preserve inherited protection/availability priorities. On registered optimization opportunities with current eligibility and history, use $w_0$ for FP or current $w$ for CP/DU/FU; adaptive policies also require readiness. Hold $w$, anchor stiffness and selected $U$ throughout every candidate rollout. Do not simulate future fit updates.
\item Map and preflight the finite menu in native governor copies; roll out the retained force PI/filter, reference limits, lease and common corrected-feedback continuation. Score candidates relative to feedback, then select by fixed order. When prediction is unavailable, use the existing corrected-feedback fallback and its protection semantics.
\item Submit only the selected native command on the real clock. Subsequent arrived packets retain the actual synthesized references for replay; no candidate-predicted reference enters that history. Clone fit, radius, history and queue state together with plant/controller state when branching.
\end{enumerate}

\subsection{Solver, initialization and failures}
\label{sec:s_solver}
Let $G,g$ be data-only normal-equation statistics, initialized to zero; $w=w_0$, fit time $D_f=-1$, pending anchors and counts empty, and $s_h=0$ with no maturity time. For each mature label, evaluate the main-text Eq.~\eqref{eq:prequential} before changing the fit. With $\widetilde x=x/s_F$, $s_F=0.010$ N, and $w^-$ the \emph{current} coefficients immediately before that label, the normal-equation update is given in main-text Eqs.~\eqref{eq:fitinnovation}--\eqref{eq:update}.

The unit ridge prior is added at every solve and does not decay with the data. A pivoted four-by-four elimination checks finite pivots exceeding $10^{-14}$ and finite solved coefficients \emph{before} coefficient clipping. Invalid clocks, gaps, reference discontinuity, singularity, or nonfinite labels are contract failures, not silently fitted data. Coefficient and innovation limits are numerical safeguards, not a stability proof.

Loss of contact or EXIT clears pending anchors without resetting the learned weights or maturity counts. An invalid current EKF packet prevents new anchors and current prediction eligibility; existing replays use their sealed anchor stiffness. Missing continuous history prevents prediction and invokes the retained feedback path. The fit state therefore distinguishes ``previously ready'' from ``currently eligible.'' Every full run starts afresh; same-state development branches copy the complete correction/history state at the checkpoint. No event-dependent fit reset is introduced.

\section{Frozen model provenance and conditional identities}
\label{sec:s_models}
\subsection{Frozen models versus online identification}
\label{sec:s_identification}
The physical coefficients $(\alpha,\beta,\gamma)$ are inherited from a development identification of the normal response. Five earlier development parents, ten observation conditions, and 43 unique native comparisons were used. The target was the 300-ms differential raw force of a candidate relative to feedback, driven by the difference in their actually executed references. Anchor stiffness and effective inertia were held causally. A bounded nonlinear least-squares fit used coefficient bounds $[0.25,4]$, initial values of one, and the trust-region reflective method; it terminated after 16 function evaluations. These are effective response scalings, not independently identified physical masses. Three additional previously viewed parents supplied validation only.

The prior correction coefficients are
\begin{equation*}\begin{split}
w_0={}&(-1.28430544,\ 0.31499488,\\
      &\phantom{(}0.66457280,\ 1.51094035)^\top.
\end{split}\end{equation*}
They come from a separate frozen calibration with five development configurations (ten captures) and three validation configurations (six captures). The offline target is \emph{filtered} observed force minus a filtered mechanical baseline on fixed baseline-forecast trajectory surrogates up to 300 ms. Future observations supply labels only; future actually executed references are not inputs to that offline surrogate. Each raw basis column $x_j$ is passed through that same averaging queue and coefficient-$1/11$ low-pass recurrence, initialized to zero for the additive basis; denote the result $X_j=\mathcal L\{x_j\}$. With training RMS scale $s_j$, regression uses $X_j/s_j$, no centering or intercept, and ridge regularization 0.01. Exported coefficients are $w_{0,j}=\beta_j/s_j$, so deployment adds $x^\top w_0$ in raw-force units \emph{before} the filter. The additive basis has zero initial state because the baseline carries the anchor's filter state. The offline transformation is thus not an unreported double filtering or a force-unit mismatch.

However, offline and online objectives are different: the prior minimizes a filtered fixed-trajectory discrepancy, while the main-text online fit update fits raw arrived-reference replay labels. The online common scale $s_F$ divides both features and target and does not redefine $w$. Dimensional compatibility does not establish identical optimal coefficients, identical transient initialization, or a Bayesian prior/posterior interpretation.
The mismatch between the offline calibration objective and the online adaptation objective is therefore a limitation of the evaluated method.

Offline calibration used equal weighting over configuration, condition, and horizon. Five leave-one-configuration-out fits and one all-five fit were made; the latter supplies the deployed prior. Its feature rank was four and condition number 31.918. These antecedent data are not new outcomes in this paper. The four online coefficients are the only learned quantities changed during the evaluated runs; the inherited mechanical identification and neural network weights remain frozen.

\subsection{Conditional expected-cost identities}
\label{sec:s_identities}
For conditional means $\mu_i$, the expected cost difference instead obeys
\begin{equation}
 \mathbb E[J_i-J_0]=\langle(\mu_i-F_d)^2-(\mu_0-F_d)^2
              +\operatorname{Var}F_i-\operatorname{Var}F_0\rangle .\label{eq:s_variance}
\end{equation}
Equal shared variance cancels in this expectation. For baseline error $e=F_0-F_d$ and response $d=F_i-F_0$,
\begin{equation}
 \mathbb E[J_i-J_0]=\langle2\mu_e\mu_d+\mu_d^2
           +2\operatorname{Cov}(e,d)+\operatorname{Var}(d)\rangle .
\end{equation}
These conditional identities cannot predict whether DU will improve or degrade the measured closed loop. Similarly, a shared deterministic correction $c$ changes a relative squared cost by $2\langle c(q_i-q_0)\rangle$ \emph{if the underlying trajectories are held fixed}. In the implemented rollout the correction also changes predicted feedback and hence references; that fixed-trajectory identity is not a complete closed-loop model.

\section{Experimental integrity and treatment checks}
\label{sec:s_integrity}

Before scoring, state restoration and deterministic repeat consistency were verified. The formal evaluation comprises 40 complete runs across four physical configurations, two observation conditions, and five policies.

The four principal policy contrasts were evaluated using the predefined scoring windows and
configuration-equal aggregation. The separate 80-branch development set was used only for development-stage prediction evaluation and was not included in the formal full-policy comparisons.

The reported results preserve the distinction between development and evaluation configurations. No independent evaluation outcome was used to retune model coefficients, decision thresholds, or controller parameters.

\section{Complete figure ranges and retained PI histories}
\label{sec:s_figures}
Figure~\ref{fig:s_fullrange} keeps the full engineering-reference range underlying the local views in main-text Figure~\ref{fig:parent}. Table~\ref{tab:s_effects} reports the same frozen configuration contrasts. Exact zeros and very small nonzero values remain distinct; values smaller than the displayed scale are not treated as zero. Figure~\ref{fig:s_pi} presents the corresponding PI-integral histories for the two complete-run examples shown in main-text Figures~\ref{fig:stepcase} and~\ref{fig:rampcase}. The two complete runs remain separate histories; these traces do not identify an independent PI mediation effect.
\begin{figure}[!htbp]
\centering
\includegraphics[width=\linewidth,height=0.65\textheight,keepaspectratio]{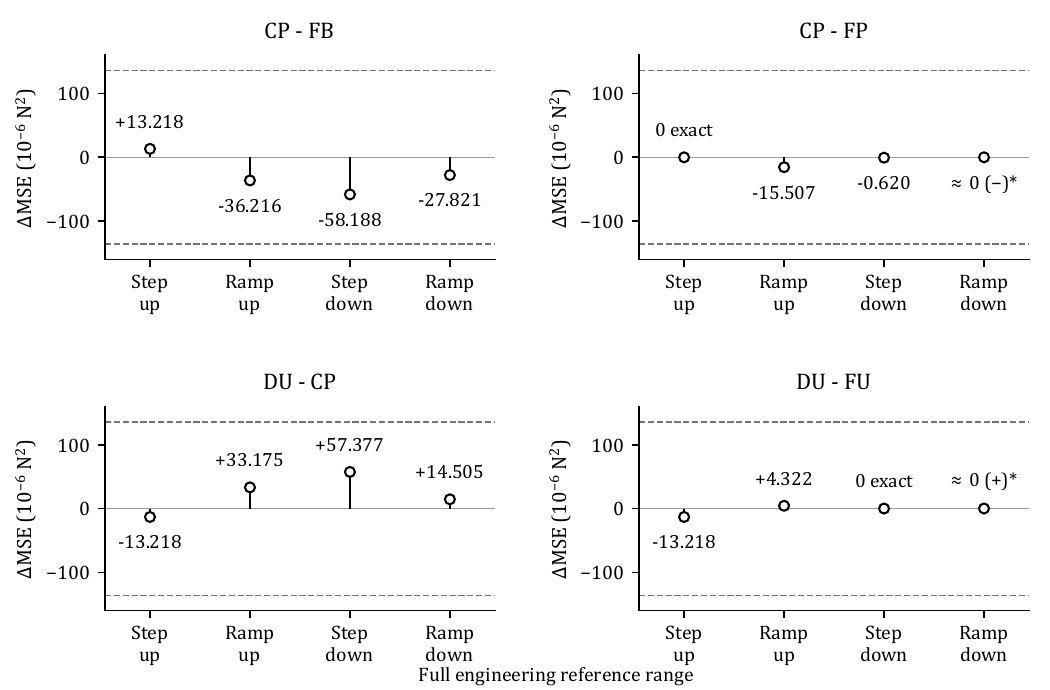}
\caption{Full-range configuration-level primary-MSE contrasts. Dashed lines denote the frozen $\pm1.36\times10^{-4}$ N$^2$ engineering reference; smaller effects are retained. Labels marked $\approx0$ and an asterisk are strictly nonzero, with the sign shown; exact values are in Table~\ref{tab:s_effects}.}\label{fig:s_fullrange}
\end{figure}
\begin{table}[!htbp]
\centering\small
\caption{Frozen primary-MSE differences in main-text Figure~\ref{fig:parent}, in N$^2$. Nonzero values are displayed to 12 significant digits; exact zeros are identified separately.}
\label{tab:s_effects}
\begin{tabular}{llrl}\toprule
Configuration & Contrast & $\Delta$MSE (N$^2$) & Exact zero\\\midrule
step up & CP--FB & $1.32177875807\times10^{-5}$ & No\\
ramp up & CP--FB & $-3.62164615750\times10^{-5}$ & No\\
step down & CP--FB & $-5.81879129667\times10^{-5}$ & No\\
ramp down & CP--FB & $-2.78211933486\times10^{-5}$ & No\\
step up & CP--FP & $0$ & Yes\\
ramp up & CP--FP & $-1.55071912965\times10^{-5}$ & No\\
step down & CP--FP & $-6.20358695982\times10^{-7}$ & No\\
ramp down & CP--FP & $-1.37109423207\times10^{-11}$ & No\\
step up & DU--CP & $-1.32177875807\times10^{-5}$ & No\\
ramp up & DU--CP & $3.31753112255\times10^{-5}$ & No\\
step down & DU--CP & $5.73772400826\times10^{-5}$ & No\\
ramp down & DU--CP & $1.45052421300\times10^{-5}$ & No\\
step up & DU--FU & $-1.32177875807\times10^{-5}$ & No\\
ramp up & DU--FU & $4.32233363490\times10^{-6}$ & No\\
step down & DU--FU & $0$ & Yes\\
ramp down & DU--FU & $4.76693424317\times10^{-12}$ & No\\
\bottomrule\end{tabular}
\end{table}

\begin{figure}[!htb]
\centering
\includegraphics[width=\linewidth,height=0.65\textheight,keepaspectratio]{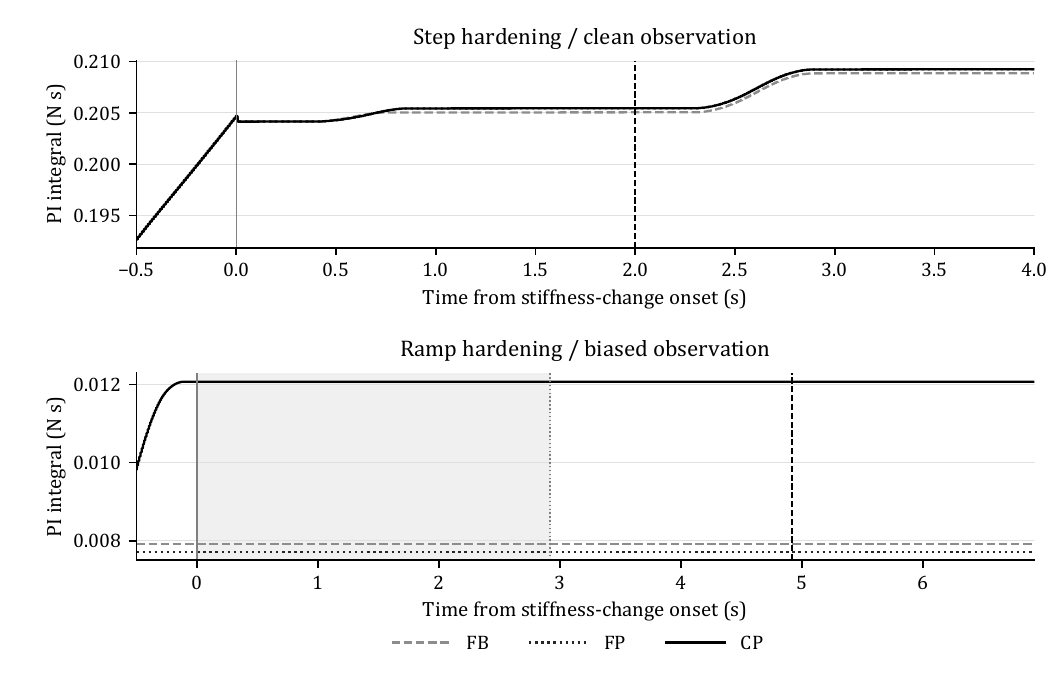}
\caption{PI-integral histories for the two complete-run examples. Curves use the original time ranges and 2-ms display decimation without smoothing or vertical offsets. Event timing is offline context; the full primary scoring window includes 2 s after the event ends.}\label{fig:s_pi}
\end{figure}

\clearpage 
\endgroup

%% file: references.bib
@article{AbuDakka2020,
  author     = {Abu-Dakka, F. J. and Saveriano, M.},
  title      = {Variable impedance control and learning---A review},
  journal    = {Frontiers in Robotics and AI},
  year       = {2020},
  volume     = {7},
  note       = {Art. no. 590681},
  doi        = {10.3389/frobt.2020.590681},
  url        = {https://doi.org/10.3389/frobt.2020.590681}
}

@article{Bertsekas2024,
  author     = {Bertsekas, D. P.},
  title      = {Model predictive control and reinforcement learning: A unified framework based on dynamic programming},
  journal    = {IFAC-PapersOnLine},
  year       = {2024},
  volume     = {58},
  number     = {18},
  pages      = {363--383},
  doi        = {10.1016/j.ifacol.2024.09.056},
  url        = {https://doi.org/10.1016/j.ifacol.2024.09.056}
}

@inproceedings{Chee2024,
  author     = {Chee, K. Y. and Silva, T. C. and Hsieh, M. A. and Pappas, G. J.},
  title      = {Uncertainty quantification and robustification of model-based controllers using conformal prediction},
  booktitle  = {Proceedings of the 6th Annual Learning for Dynamics \& Control Conference},
  editor     = {A. Abate and M. Cannon and K. Margellos and A. Papachristodoulou},
  series     = {Proceedings of Machine Learning Research},
  publisher  = {PMLR},
  year       = {2024},
  volume     = {242},
  pages      = {528--540},
  url        = {https://proceedings.mlr.press/v242/chee24a.html}
}

@inproceedings{Chua2018,
  author     = {Chua, K. and Calandra, R. and McAllister, R. and Levine, S.},
  title      = {Deep reinforcement learning in a handful of trials using probabilistic dynamics models},
  booktitle  = {Advances in neural information processing systems},
  editor     = {S. Bengio and H. Wallach and H. Larochelle and K. Grauman and N. Cesa-Bianchi and R. Garnett},
  publisher  = {Curran Associates, Inc},
  year       = {2018},
  volume     = {31},
  pages      = {4754--4765},
  url        = {https://proceedings.neurips.cc/paper_files/paper/2018/hash/3de568f8597b94bda53149c7d7f5958c-Abstract.html}
}

@inproceedings{DeLuca2005,
  author     = {{De Luca}, A. and Mattone, R.},
  title      = {Sensorless robot collision detection and hybrid force/motion control},
  booktitle  = {Proceedings of the 2005 IEEE International Conference on Robotics and Automation},
  publisher  = {IEEE},
  year       = {2005},
  pages      = {999--1004},
  doi        = {10.1109/ROBOT.2005.1570247},
  url        = {https://doi.org/10.1109/ROBOT.2005.1570247}
}

@inproceedings{Donti2017,
  author     = {Donti, P. L. and Amos, B. and Kolter, J. Z.},
  title      = {Task-based end-to-end model learning in stochastic optimization},
  booktitle  = {Advances in neural information processing systems},
  editor     = {I. Guyon and U. von Luxburg and S. Bengio and H. Wallach and R. Fergus and S. Vishwanathan and R. Garnett},
  publisher  = {Curran Associates, Inc},
  year       = {2017},
  volume     = {30},
  pages      = {5484--5494},
  url        = {https://proceedings.neurips.cc/paper_files/paper/2017/hash/3fc2c60b5782f641f76bcefc39fb2392-Abstract.html}
}

@inproceedings{Farinhas2024,
  author     = {Farinhas, A. and Zerva, C. and Ulmer, D. and Martins, A. F. T.},
  title      = {Non-exchangeable conformal risk control},
  booktitle  = {International Conference on Learning Representations 2024},
  editor     = {B. Kim and Y. Yue and S. Chaudhuri and K. Fragkiadaki and M. Khan and Y. Sun},
  year       = {2024},
  pages      = {50952--50966},
  url        = {https://proceedings.iclr.cc/paper_files/paper/2024/hash/de04896f011beff76c91e094f72727f4-Abstract-Conference.html}
}

@article{Formentin2021,
  author     = {Formentin, S. and Chiuso, A.},
  title      = {Control-oriented regularization for linear system identification},
  journal    = {Automatica},
  year       = {2021},
  volume     = {127},
  note       = {Art. no. 109539},
  doi        = {10.1016/j.automatica.2021.109539},
  url        = {https://doi.org/10.1016/j.automatica.2021.109539}
}

@article{Garone2017,
  author     = {Garone, E. and {Di Cairano}, S. and Kolmanovsky, I. V.},
  title      = {Reference and command governors for systems with constraints: A survey on theory and applications},
  journal    = {Automatica},
  year       = {2017},
  volume     = {75},
  pages      = {306--328},
  doi        = {10.1016/j.automatica.2016.08.013},
  url        = {https://doi.org/10.1016/j.automatica.2016.08.013}
}

@article{Haddadin2017,
  author     = {Haddadin, S. and {De Luca}, A. and Albu-Sch{\"a}ffer, A.},
  title      = {Robot collisions: A survey on detection, isolation, and identification},
  journal    = {IEEE Transactions on Robotics},
  year       = {2017},
  volume     = {33},
  number     = {6},
  pages      = {1292--1312},
  doi        = {10.1109/TRO.2017.2723903},
  url        = {https://doi.org/10.1109/TRO.2017.2723903}
}

@article{Haddadin2024,
  author     = {Haddadin, S. and Shahriari, E.},
  title      = {Unified force-impedance control},
  journal    = {The International Journal of Robotics Research},
  year       = {2024},
  volume     = {43},
  number     = {13},
  pages      = {2112--2141},
  doi        = {10.1177/02783649241249194},
  url        = {https://doi.org/10.1177/02783649241249194}
}

@inproceedings{Haninger2024,
  author     = {Haninger, K. and Samuel, K. and Rozzi, F. and Oh, S. and Roveda, L.},
  title      = {Differentiable compliant contact primitives for estimation and model predictive control},
  booktitle  = {2024 IEEE International Conference on Robotics and Automation (ICRA)},
  publisher  = {IEEE},
  year       = {2024},
  pages      = {17146--17152},
  doi        = {10.1109/ICRA57147.2024.10611406},
  url        = {https://doi.org/10.1109/ICRA57147.2024.10611406}
}

@article{Hewing2020a,
  author     = {Hewing, L. and Kabzan, J. and Zeilinger, M. N.},
  title      = {Cautious model predictive control using {Gaussian} process regression},
  journal    = {IEEE Transactions on Control Systems Technology},
  year       = {2020},
  volume     = {28},
  number     = {6},
  pages      = {2736--2743},
  doi        = {10.1109/TCST.2019.2949757},
  url        = {https://doi.org/10.1109/TCST.2019.2949757}
}

@article{Hewing2020b,
  author     = {Hewing, L. and Wabersich, K. P. and Menner, M. and Zeilinger, M. N.},
  title      = {Learning-based model predictive control: Toward safe learning in control},
  journal    = {Annual Review of Control, Robotics, and Autonomous Systems},
  year       = {2020},
  volume     = {3},
  number     = {1},
  pages      = {269--296},
  doi        = {10.1146/annurev-control-090419-075625},
  url        = {https://doi.org/10.1146/annurev-control-090419-075625}
}

@article{Hogan1985,
  author     = {Hogan, N.},
  title      = {Impedance control: An approach to manipulation: {Part I}---Theory},
  journal    = {Journal of Dynamic Systems, Measurement, and Control},
  year       = {1985},
  volume     = {107},
  number     = {1},
  pages      = {1--7},
  doi        = {10.1115/1.3140702},
  url        = {https://doi.org/10.1115/1.3140702}
}

@inproceedings{Huang2024,
  author     = {Huang, W.-C. and Aydinoglu, A. and Jin, W. and Posa, M.},
  title      = {Adaptive contact-implicit model predictive control with online residual learning},
  booktitle  = {2024 IEEE International Conference on Robotics and Automation (ICRA)},
  publisher  = {IEEE},
  year       = {2024},
  pages      = {5822--5828},
  doi        = {10.1109/ICRA57147.2024.10610416},
  url        = {https://doi.org/10.1109/ICRA57147.2024.10610416}
}

@inproceedings{Johannink2019,
  author     = {Johannink, T. and Bahl, S. and Nair, A. and Luo, J. and Kumar, A. and Loskyll, M. and {Aparicio Ojea}, J. and Solowjow, E. and Levine, S.},
  title      = {Residual reinforcement learning for robot control},
  booktitle  = {2019 International Conference on Robotics and Automation (ICRA)},
  publisher  = {IEEE},
  year       = {2019},
  pages      = {6023--6029},
  doi        = {10.1109/ICRA.2019.8794127},
  url        = {https://doi.org/10.1109/ICRA.2019.8794127}
}

@inproceedings{Jordana2024,
  author     = {Jordana, A. and Kleff, S. and Carpentier, J. and Mansard, N. and Righetti, L.},
  title      = {Force feedback model-predictive control via online estimation},
  booktitle  = {2024 IEEE International Conference on Robotics and Automation (ICRA)},
  publisher  = {IEEE},
  year       = {2024},
  pages      = {11503--11509},
  doi        = {10.1109/ICRA57147.2024.10611156},
  url        = {https://doi.org/10.1109/ICRA57147.2024.10611156}
}

@article{Khader2020,
  author     = {Khader, S. A. and Yin, H. and Falco, P. and Kragic, D.},
  title      = {Data-efficient model learning and prediction for contact-rich manipulation tasks},
  journal    = {IEEE Robotics and Automation Letters},
  year       = {2020},
  volume     = {5},
  number     = {3},
  pages      = {4321--4328},
  doi        = {10.1109/LRA.2020.2996067},
  url        = {https://doi.org/10.1109/LRA.2020.2996067}
}

@article{Kronander2016,
  author     = {Kronander, K. and Billard, A.},
  title      = {Stability considerations for variable impedance control},
  journal    = {IEEE Transactions on Robotics},
  year       = {2016},
  volume     = {32},
  number     = {5},
  pages      = {1298--1305},
  doi        = {10.1109/TRO.2016.2593492},
  url        = {https://doi.org/10.1109/TRO.2016.2593492}
}

@inproceedings{Laroche2019,
  author     = {Laroche, R. and Trichelair, P. and {Tachet des Combes}, R.},
  title      = {Safe policy improvement with baseline bootstrapping},
  booktitle  = {Proceedings of the 36th International Conference on Machine Learning},
  editor     = {K. Chaudhuri and R. Salakhutdinov},
  series     = {Proceedings of Machine Learning Research},
  publisher  = {PMLR},
  year       = {2019},
  volume     = {97},
  pages      = {3652--3661},
  url        = {https://proceedings.mlr.press/v97/laroche19a.html}
}

@article{Maeder2009,
  author     = {Maeder, U. and Borrelli, F. and Morari, M.},
  title      = {Linear offset-free model predictive control},
  journal    = {Automatica},
  year       = {2009},
  volume     = {45},
  number     = {10},
  pages      = {2214--2222},
  doi        = {10.1016/j.automatica.2009.06.005},
  url        = {https://doi.org/10.1016/j.automatica.2009.06.005}
}

@inproceedings{Magrini2014,
  author     = {Magrini, E. and Flacco, F. and {De Luca}, A.},
  title      = {Estimation of contact forces using a virtual force sensor},
  booktitle  = {2014 IEEE/RSJ International Conference on Intelligent Robots and Systems},
  publisher  = {IEEE},
  year       = {2014},
  pages      = {2126--2133},
  doi        = {10.1109/IROS.2014.6942848},
  url        = {https://doi.org/10.1109/IROS.2014.6942848}
}

@inproceedings{Mandi2022,
  author     = {Mandi, J. and Bucarey, V. and {Mulamba Ke Tchomba}, M. and Guns, T.},
  title      = {Decision-focused learning: Through the lens of learning to rank},
  booktitle  = {Proceedings of the 39th International Conference on Machine Learning},
  editor     = {K. Chaudhuri and S. Jegelka and L. Song and C. Szepesvari and G. Niu and S. Sabato},
  series     = {Proceedings of Machine Learning Research},
  publisher  = {PMLR},
  year       = {2022},
  volume     = {162},
  pages      = {14935--14947},
  url        = {https://proceedings.mlr.press/v162/mandi22a.html}
}

@article{Matschek2023,
  author     = {Matschek, J. and Bethge, J. and Findeisen, R.},
  title      = {Safe machine-learning-supported model predictive force and motion control in robotics},
  journal    = {IEEE Transactions on Control Systems Technology},
  year       = {2023},
  volume     = {31},
  number     = {6},
  pages      = {2380--2392},
  doi        = {10.1109/TCST.2023.3262987},
  url        = {https://doi.org/10.1109/TCST.2023.3262987}
}

@article{ParigiPolverini2020,
  author     = {{Parigi Polverini}, M. and Formentin, S. and Merzagora, L. and Rocco, P.},
  title      = {Mixed data-driven and model-based robot implicit force control: A hierarchical approach},
  journal    = {IEEE Transactions on Control Systems Technology},
  year       = {2020},
  volume     = {28},
  number     = {4},
  pages      = {1258--1271},
  doi        = {10.1109/TCST.2019.2908899},
  url        = {https://doi.org/10.1109/TCST.2019.2908899}
}

@article{Petrone2026,
  author     = {Petrone, V. and Puricelli, L. and Pozzi, A. and Ferrentino, E. and Chiacchio, P. and Braghin, F. and Roveda, L.},
  title      = {Optimized residual action for interaction control with learned environments},
  journal    = {IEEE Transactions on Control Systems Technology},
  year       = {2026},
  volume     = {34},
  number     = {2},
  pages      = {1044--1050},
  doi        = {10.1109/TCST.2025.3635172},
  url        = {https://doi.org/10.1109/TCST.2025.3635172}
}

@article{Roveda2021,
  author     = {Roveda, L. and Piga, D.},
  title      = {Sensorless environment stiffness and interaction force estimation for impedance control tuning in robotized interaction tasks},
  journal    = {Autonomous Robots},
  year       = {2021},
  volume     = {45},
  number     = {3},
  pages      = {371--388},
  doi        = {10.1007/s10514-021-09970-z},
  url        = {https://doi.org/10.1007/s10514-021-09970-z}
}

@inproceedings{Saad2025,
  author     = {Saad, K. and Petrone, V. and Ferrentino, E. and Chiacchio, P. and Braghin, F. and Roveda, L.},
  title      = {Augmenting neural networks-based model approximators in robotic force-tracking tasks},
  booktitle  = {Proceedings of the 22nd International Conference on Informatics in Control, Automation and Robotics (ICINCO 2025)},
  publisher  = {SCITEPRESS},
  year       = {2025},
  volume     = {2},
  pages      = {394--401},
  doi        = {10.5220/0013830700003982},
  url        = {https://doi.org/10.5220/0013830700003982}
}

@article{Shim2024,
  author     = {Shim, J. and Lee, S. and Jeon, D. and Ha, J.-I.},
  title      = {Contact force estimation using uncertain torque model and friction models for robot manipulator},
  journal    = {IEEE Transactions on Industrial Electronics},
  year       = {2024},
  volume     = {71},
  number     = {10},
  pages      = {12634--12644},
  doi        = {10.1109/TIE.2024.3352145},
  url        = {https://doi.org/10.1109/TIE.2024.3352145}
}

@article{Suomalainen2022,
  author     = {Suomalainen, M. and Karayiannidis, Y. and Kyrki, V.},
  title      = {A survey of robot manipulation in contact},
  journal    = {Robotics and Autonomous Systems},
  year       = {2022},
  volume     = {156},
  note       = {Art. no. 104224},
  doi        = {10.1016/j.robot.2022.104224},
  url        = {https://doi.org/10.1016/j.robot.2022.104224}
}

@inproceedings{Todorov2012,
  author     = {Todorov, E. and Erez, T. and Tassa, Y.},
  title      = {{MuJoCo}: A physics engine for model-based control},
  booktitle  = {2012 IEEE/RSJ International Conference on Intelligent Robots and Systems},
  publisher  = {IEEE},
  year       = {2012},
  pages      = {5026--5033},
  doi        = {10.1109/IROS.2012.6386109},
  url        = {https://doi.org/10.1109/IROS.2012.6386109}
}

@inproceedings{Tracy2025,
  author     = {Tracy, K. and Manchester, Z. and Jain, A. and Go, K. and Schaal, S. and Erez, T. and Tassa, Y.},
  title      = {Efficient online learning of contact force models for connector insertion},
  booktitle  = {2025 IEEE International Conference on Robotics and Automation (ICRA)},
  publisher  = {IEEE},
  year       = {2025},
  pages      = {10944--10950},
  doi        = {10.1109/ICRA55743.2025.11127717},
  url        = {https://doi.org/10.1109/ICRA55743.2025.11127717}
}

@article{Wabersich2021,
  author     = {Wabersich, K. P. and Zeilinger, M. N.},
  title      = {A predictive safety filter for learning-based control of constrained nonlinear dynamical systems},
  journal    = {Automatica},
  year       = {2021},
  volume     = {129},
  note       = {Art. no. 109597},
  doi        = {10.1016/j.automatica.2021.109597},
  url        = {https://doi.org/10.1016/j.automatica.2021.109597}
}
